%% file: main.tex
\documentclass[leqno]{amsart}

\usepackage[foot]{amsaddr}

\usepackage{color}
\usepackage{geometry}
\usepackage{subfiles}
\usepackage{graphicx}
\usepackage[section]{placeins}
\usepackage{hyperref}
\usepackage{stmaryrd}
\usepackage{amsmath,amssymb,amsfonts,amsthm,textcomp}
\usepackage{mathrsfs}
\usepackage{mathtools}
\usepackage{tensor}
\usepackage{multicol}
\usepackage{subcaption}
\graphicspath{
              {./figures/}
             }

\input{commands}

\begin{document}

\title[Interfaces Far from Equilibrium in Compressible Fluid Flows]{Interfaces Far from Equilibrium in Compressible Fluid Flows}
\author{Luis Espath}
\address{School of Mathematical Sciences\\
University of Nottingham\\
Nottingham, NG7 2RD, United Kingdom}
\email{luis.espath@nottingham.ac.uk}

\date{\today}

\begin{abstract}
\noindent
\subfile{./abstract.tex}
\end{abstract}

\maketitle

\tableofcontents

\subfile{./section.tex}

\footnotesize

\bibliographystyle{unsrt}
\bibliography{bib}

\end{document}

%% file: commands.tex
\newfont{\tenbfsl}{cmbxti9 scaled 1200}
\newfont{\tenbbb}{msbm10}
\newfont{\svnbbb}{msbm8}

\newcommand{\bs}[1]{\boldsymbol{#1}}
\newcommand{\br}[1]{\boldsymbol{\mathrm{{#1}}}}
\newcommand{\cl}[1]{\mathcal{#1}}

\newcommand{\bb}[1]{\mathbb{#1}}

\newcommand{\jump}[1]{\llbracket {#1} \rrbracket}
\newcommand{\avg}[1]{\langle\mskip-4.5mu\langle {#1} \rangle\mskip-4.5mu\rangle}

\newcommand{\fr}[2]{\textstyle{\frac{{#1}}{{#2}}}}

\newcommand{\twovdots}{\mskip+2mu\colon\mskip-2mu}
\makeatletter
\def\threevdots{\mskip+4mu\vbox{\baselineskip2.25\p@ \lineskiplimit\z@
  \kern4.9\p@\hbox{.}\hbox{.}\hbox{.}}\mskip+3.8mu}
\makeatother

\newcommand{\da}{\,\mathrm{d}a}
\newcommand{\ds}{\,\mathrm{d}\sigma}

\newcommand{\srf}{\cl{S}}

\newcommand{\trans}{\scriptscriptstyle\mskip-1mu\top\mskip-2mu}

\newcommand{\tr}{\mathrm{tr}\mskip2mu}
\newcommand{\sym}{\mathrm{sym}\mskip2mu}

\newcommand{\Grad}{\mathrm{grad}\mskip2mu}
\newcommand{\Div}{\mathrm{div}\mskip2mu}

\newcommand{\Grads}{\Grad_{\mskip-2mu\scriptscriptstyle\cl{S}}}
\newcommand{\Divs}{\Div_{\mskip-4mu\scriptscriptstyle\cl{S}}}

\newtheorem{thm}{Theorem}
\newtheorem{cor}{Corollary}
\newtheorem{lem}{Lemma}
\newtheorem{prop}{Proposition}
\newtheorem{rmk}{Remark}
\newtheorem{set}{Definition}
\newtheorem{post}{Postulate}

\newcommand{\varthetas}{\vartheta_{\mskip-3mu\scriptscriptstyle\cl{S}}}

\newcommand{\bsTs}{\br{T}_{\mskip-2mu\scriptscriptstyle\cl{S}}}
\newcommand{\bsqs}{\bs{q}_{\mskip-2mu\scriptscriptstyle\cl{S}}}

\newcommand{\vel}{\bs{\upsilon}}

\newcommand{\vels}{\vel_{\mskip-3mu\scriptscriptstyle\cl{S}}}

%% file: abstract.tex
We develop a continuum-thermodynamic theory of interfaces far from equilibrium. Starting from the Rankine--Hugoniot relations, we postulate augmented interfacial balances containing a superficial heat flux associated with a generalized superficial temperature and a superficial stress whose edge traction is power conjugate to a generalized superficial velocity. Imposing an interfacial Clausius--Duhem inequality then yields a local dissipation inequality for interfaces between adjacent continua. For an impermeable interface, this inequality identifies four power-conjugate pairs, associated respectively with tangential slip velocity, temperature jumps, superficial stress, and superficial heat flux. We first formulate the two-sided conditions for such interfaces, including those arising in fluid--structure interaction. We then specialize the interfacial laws to obtain one-sided nonequilibrium boundary conditions on an impermeable wall. The framework yields thermodynamically admissible boundary conditions for compressible fluids, with hypersonic flows motivating this application. The classical Maxwell slip velocity and the Smoluchowski temperature-jump laws are recovered as an algebraic reduction; however, this reduction is not itself a thermodynamically admissible submodel of the coupled theory if thermal creep is retained. With the tangential slip and thermal-creep coefficients identified with their classical Maxwell values and Onsager symmetry imposed on the tangential mobility matrix, thermodynamic admissibility yields an explicit lower bound on the superficial heat-conductivity coefficient, which the classical Maxwell--Smoluchowski laws leave unspecified. Superficial heat redistribution and slip power enter the generalized Smoluchowski condition through the interfacial energy balance. The coupled law allows tangential traction to drive a superficial heat flux even when the gas temperature is uniform along the wall.
\\
\textbf{AMS subject classifications:}
$\cdot$
80A17
$\cdot$
76N15
$\cdot$
76P05
$\cdot$

%% file: section.tex
\section{Introduction}

Interface conditions, and in particular, boundary conditions, play a central role in the modelling of compressible fluids far from equilibrium. Thus here, we formulate the interfacial balances and the Clausius--Duhem inequality without an expansion about equilibrium, allowing finite tangential slip and finite temperature jumps. In regimes where the classical no-slip and temperature-continuity assumptions cease to be valid, such as rarefied gases or hypersonic flows, the exchange of momentum and heat across a surface must be represented by additional constitutive laws. The classical Maxwell slip velocity condition and the Smoluchowski temperature-jump condition provide such laws and remain central in continuum descriptions of rarefied-gas effects. These conditions are usually motivated from kinetic theory and accommodation arguments, and are often prescribed independently at the boundary. From the viewpoint of continuum thermodynamics, however, slip velocity and temperature jump must be established from dissipative interfacial processes. Their admissibility should therefore arise from an interfacial form of the Clausius--Duhem inequality, namely an interfacial imbalance of entropy. This becomes particularly important when superficial heat fluxes and superficial stresses are accounted for.

Owing to the importance of boundary conditions in the prediction of aerodynamic coefficients and thermal loads, many authors have sought to develop more accurate boundary conditions while building upon the classical works of Maxwell \cite{Max79} and Smoluchowski \cite{Smo98}. Waldmann \cite{Wal67} developed a thermodynamic analysis of boundary conditions at fluid interfaces, relating Maxwell's thermal slip and mechanical superficial heat flow through an Onsager relation and deriving coupled constitutive laws from interfacial entropy production. Bedeaux, Albano, \& Mazur \cite{Bed76} extended this framework to interfaces supporting singular energy and entropy densities, recovering the same Onsager-coupled structure while also accounting for surface tension effects. Although the Maxwell--Smoluchowski boundary conditions are more realistic than no-slip and temperature-continuity wall conditions in rarefied regimes, several studies have reported that these may fail to predict wall quantities accurately when compared with direct simulation Monte Carlo (DSMC) and controlled experiments. Greenshields \& Reese \cite{Gre12} revisited Patterson's moment-based temperature-jump condition and compared Navier--Stokes--Fourier simulations with DSMC for Mach 10 flow around a cylinder and Mach 12.7 flow over a flat plate. They observed that the classical Smoluchowski temperature-jump law can substantially overpredict the wall-adjacent gas temperature; that is, the temperature trace, whereas Patterson's modified jump length provides improved agreement with DSMC. Le et al. \cite{le12} introduced Langmuir--Maxwell and Langmuir--Smoluchowski boundary conditions by combining the classical Maxwell--Smoluchowski slip/jump framework with Langmuir adsorption isotherms. Their hypersonic calculations for flat plates, cylinders, and sharp wedges showed improved surface-pressure predictions relative to the classical Maxwell--Smoluchowski conditions, while also indicating that the predicted temperature jumps and slip velocities remain sensitive to the chosen wall model. Le et al. \cite{le15} considered NACA0012 airfoil and sharp biconic configurations using second-order nonequilibrium boundary conditions for both the slip velocity and temperature jump. Their results again demonstrate that first-order Maxwell--Smoluchowski conditions may produce appreciable discrepancies relative to DSMC data, particularly in surface gas temperature, drag, heat transfer, and other wall-sensitive quantities. The discrepancies described above should not be attributed solely to the boundary conditions, since the Navier--Stokes--Fourier equations themselves may lose validity in strongly nonequilibrium or transitional regimes.

The idea that boundary conditions should be derived from interfacial balance laws is closely related to the thermomechanical theory of body-environment interfaces developed by Fried \& Gurtin \cite{Fri07}. In their framework, the boundary is endowed with superficial energy, entropy, stress, and heat flux, and the balance of linear momentum, balance of energy, and imbalance of entropy lead to thermodynamically admissible boundary conditions, including Navier slip and Newton cooling as particular reduced cases. In an earlier work, Fried \cite{Fri95} developed an Eulerian description of interfacial dissipation in which mass flux and tangential slip are conjugate to energy release and friction, respectively, and used the imbalance of entropy to restrict coupled supplemental constitutive relations. Fried's formulation includes compressible fluids and allows mass transfer during phase transition. It assumes continuous temperature and omits superficial stress and superficial heat flux. Fried \& Shen \cite{Fri99} extended this approach to finite temperature jumps, with a general two-sided formulation admitting coupled mass transfer, slip, and thermal exchange.

Starting from the Rankine--Hugoniot relations, we postulate augmented interfacial balances containing a superficial heat flux associated with a generalized superficial temperature and a superficial stress associated with a generalized superficial velocity. Here, the interface laws couple the traces of two adjoining continua, with the coefficients in the generalized superficial velocity and temperature set to represent the mechanical and thermal interfacial response. Each velocity choice determines the surface traction jump through the balance of linear momentum and identifies the effective tangential traction conjugate to slip. Each temperature choice determines how the superficial heat flux enters the interfacial imbalance of entropy, and how the normal bulk heat fluxes enter the dissipation inequality. Combining the total energy balance with the interfacial Clausius--Duhem inequality yields the associated two-sided dissipation inequality, from which we develop coupled constitutive conditions for superficial heat flow and tangential slip at impermeable interfaces. This construction generalizes the temperature and velocity assignments associated with superficial heat flux and superficial stress used by Fried \& Gurtin, admitting the mean temperature, the temperature of either adjoining continuum, as well as mean velocity, relative tangential slip, and the velocity of either adjoining continuum.

The main contribution of our work is \emph{(i)} to formulate a unified interfacial continuum theory based on augmented Rankine--Hugoniot balances for adjacent continua, incorporating superficial heat flux associated with a generalized superficial temperature and superficial stress associated with a generalized superficial velocity; \emph{(ii)} to develop two-sided interface conditions and their specializations to fluid--structure interaction and impermeable walls, motivated by compressible and hypersonic flows; and \emph{(iii)} to recover the classical Maxwell--Smoluchowski slip and temperature-jump laws as algebraic reductions and characterize their thermodynamic admissibility within the proposed framework. In particular, when thermal creep is retained, the classical pair is not a thermodynamically admissible submodel of the coupled theory. Without thermal creep, however, it satisfies the total interfacial dissipation inequality, although individual contributions may be negative. The coupled constitutive construction relates the slip velocity and superficial heat flux to the effective tangential traction and surface temperature gradient through a mobility matrix with positive-semidefinite symmetric part, while a separate scalar relation couples the temperature jump to the effective normal heat flux at the wall. Identifying the slip and thermal-creep coefficients with their Maxwell values and imposing Onsager symmetry yields an explicit lower bound on the superficial heat-conductivity coefficient. Finally, the generalized temperature-jump condition retains the superficial heat-redistribution and slip-power terms of the thermal boundary condition of Fried \& Gurtin \cite[(9.5)]{Fri07}. In the coupled law, the surface divergence of the superficial heat flux also depends on tangential traction, and can therefore change the normal gas heat flux required for a given temperature jump.

The paper is organized as follows. Section \S\ref{sc:r.h.relations} records the Rankine--Hugoniot relations and the Clausius--Duhem inequality on a moving singular surface. Section \S\ref{sc:noneq.interfaces} establishes sufficient conditions for the admissibility of the two-sided interfacial laws and specializes them to fluid--structure interaction. Section \S\ref{sc:boundary.conditions} establishes the corresponding one-sided wall results, relates them to the Maxwell--Smoluchowski laws, and gives their dimensionless form.

\section{Local balance laws at a shock}\label{sc:r.h.relations}

We record the classical Rankine--Hugoniot relations and interfacial imbalance of entropy used by Fried \cite{Fri95}. Let \(\varrho\) denote the mass density, \(\vel\) the velocity, and \(\vartheta\) the absolute temperature. Moreover, let \(\jump{\varphi} \coloneqq \varphi^+ - \varphi^-\) denote the jump of a field \(\varphi\) across a shock \(\srf_t\) with normal \(\bs{m}\), oriented from the minus side to the plus side of the shock, with \(\varphi^\pm\) being the restriction of \(\varphi\) to \(\srf_t\), and \(\avg{\varphi} \coloneqq \fr{1}{2}(\varphi^+ + \varphi^-)\) denoting the average of \(\varphi\) across a shock \(\srf_t\). Define the one-sided normal mass fluxes relative to \(\srf_t\) by
\begin{equation}\label{eq:mass.flux.def}
\jmath^\pm \coloneqq \varrho^\pm(\xi - \vel^\pm \cdot \bs{m}),
\end{equation}
where \(\xi\) is the shock speed. The mass balance below enforces \(\jmath^+=\jmath^-\); in the remaining relations, \(\jmath\) denotes this common value. The jump conditions associated with the balances of mass, linear momentum, and energy and with the imbalance of entropy are
\begin{equation}\label{eq:shock.jump.system}
\left\{
\begin{aligned}
& \jump{\jmath} = 0, \\[4pt]
& \jmath \jump{\vel} + \jump{\br{T}} \bs{m}=\bs{0}, \\[4pt]
& \jmath \jump{\varepsilon} + \jump{\vel} \cdot \avg{\br{T}} \bs{m} - \jump{\bs{q}} \cdot \bs{m} = 0, \\[4pt]
& \jmath \jump{\eta} - \Big\llbracket\dfrac{\bs{q}}{\vartheta}\Big\rrbracket \cdot \bs{m} \le 0.
\end{aligned}
\right.
\end{equation}
Here, \(\varepsilon\) is the specific internal energy, \(\eta\) is the specific entropy, \(\br{T}\) is the Cauchy stress tensor, and \(\bs{q}\) is the heat flux vector. The first three expressions in \eqref{eq:shock.jump.system} are the Rankine--Hugoniot jump conditions, while the last expression is the Clausius--Duhem inequality at the shock.

\section{Two-Sided Interface Conditions Between Adjacent Continua}\label{sc:noneq.interfaces}

To derive the interface conditions between adjacent continua, we consider a smooth interface \(\srf_t\) separating these adjacent regions. Moreover, we consider a smooth oriented surface patch \(\cl{I} \subseteq \srf_t\), with boundary edge \(\partial\cl{I}\). The unit normal to \(\cl{I}\) is denoted by \(\bs{n}\) and is directed into the minus region. That is, in reducing the shock relations recorded in the preceding section to the interface, we set \(\bs{m}=-\bs{n}\). The outward unit tangent-normal to \(\partial\cl{I}\), tangent to \(\cl{I}\), is denoted by \(\bs{\nu}\). We allow the interface to support superficial stress and superficial heat flux. Thus, we let \(\bsTs\) denote a symmetric superficial stress and \(\bsqs\) denote the superficial heat flux, with \(\bsTs = \bsTs^{\trans}\), \(\bsTs \bs{n} = \bs{0}\), and \(\bsqs \cdot \bs{n} = 0\). Let the projector onto the tangent plane of \(\cl{I}\) be
\begin{equation}
\br{P}\coloneqq \bs{1}-\bs{n}\otimes\bs{n},
\end{equation}
and we introduce the tangential slip velocity
\begin{equation}\label{eq:relative.tangential.field.def}
\bs{\varpi}\coloneqq\br{P}\jump{\vel}.
\end{equation}
Next, we define a generalized superficial velocity \(\vels\) as follows.
\begin{set}{Generalized superficial velocity.}\label{set:generalized.superficial.velocity.field}
Let \(\kappa_{\mathrm{m}},\kappa_{\mathrm{r}}\in\bb{R}\) be arbitrary but fixed dimensionless constants. Define the generalized superficial velocity as
\begin{equation}\label{eq:surface.carrier.velocity}
\vels\coloneqq\kappa_{\mathrm{m}}\avg{\vel}+\kappa_{\mathrm{r}}\bs{\varpi}.
\end{equation}
\end{set}
Thus, in view of Definition \ref{set:generalized.superficial.velocity.field}, we stipulate that the mechanical edge power is given by
\begin{equation}\label{eq:side.edge.power}
\int\limits_{\partial\cl{I}} (\bsTs\bs{\nu})\cdot\vels \ds_t=\kappa_{\mathrm{m}}\int\limits_{\partial\cl{I}} (\bsTs\bs{\nu})\cdot\avg{\vel} \ds_t+\kappa_{\mathrm{r}}\int\limits_{\partial\cl{I}} (\bsTs\bs{\nu})\cdot\bs{\varpi} \ds_t.
\end{equation}
Under a change of frame \(\bs{x}^{*}=\br{Q}(t)\bs{x}+\bs{b}(t)\), with rotation \(\br{Q}\) and translation \(\bs{b}\), the generalized superficial velocity transforms as \(\vels^{*}=\br{Q}\vels+\kappa_{\mathrm{m}}(\dot{\br{Q}}\bs{x}+\dot{\bs{b}})\). Thus, \(\kappa_{\mathrm{m}}=1\) gives the transformation of an ordinary velocity, while \(\kappa_{\mathrm{m}}=0\) gives that of a relative velocity. With \(\br{P}^{*}=\br{Q}\br{P}\br{Q}^{\mskip-2mu\trans}\) and \(\bsTs^{*}=\br{Q}\bsTs\br{Q}^{\mskip-2mu\trans}\), the skew symmetry of \(\br{Q}^{\mskip-2mu\trans}\dot{\br{Q}}\) yields
\begin{equation}
\br{P}^{*}\sym(\Grads^{*}\vels^{*})\br{P}^{*}=\br{Q}\big(\br{P}\sym(\Grads\vels)\br{P}\big)\br{Q}^{\mskip-2mu\trans}.
\end{equation}
Thus, \(\bsTs^{*}\twovdots \mskip2mu \Grads^{*}\vels^{*}=\bsTs\twovdots \mskip2mu \Grads\vels\) is frame indifferent.

The superficial heat flux \(\bsqs\) is tangent to \(\cl{I}\) with the convention that \(\bsqs\cdot\bs{\nu}>0\) corresponds to heat leaving the surface patch through \(\partial\cl{I}\). Its contribution to the heat flow into the patch across the boundary edge \(\partial\cl{I}\) is
\begin{equation}
-\int\limits_{\partial\cl{I}} \bsqs \cdot \bs{\nu} \ds_t.
\end{equation}
Next, let \(\varthetas>0\) be a generalized superficial temperature: an interfacial absolute temperature associated with the superficial entropy flux, and defined as follows.
\begin{set}{Generalized superficial temperature.}\label{set:generalized.superficial.temperature.field}
Let \(\alpha\in[-\fr{1}{2},\fr{1}{2}]\) be an arbitrary but fixed dimensionless constant. Define the generalized superficial temperature by
\begin{equation}\label{eq:superficial.temperature.family}
\varthetas\coloneqq\avg{\vartheta}+\alpha\jump{\vartheta}=(\fr{1}{2}+\alpha)\vartheta^++(\fr{1}{2}-\alpha)\vartheta^-.
\end{equation}
\end{set}
Accordingly, in view of Definition \ref{set:generalized.superficial.temperature.field}, the corresponding superficial entropy flow into the patch is
\begin{equation}
-\int\limits_{\partial\cl{I}} \dfrac{\bsqs \cdot \bs{\nu}}{\varthetas} \ds_t.
\end{equation}

The generalized partwise Rankine--Hugoniot relations represent the net supply from the adjoining bulk continua to the interface patch and are presented as follows.

\begin{post}{Partwise jump relations at the interface.}\label{post:interface.laws}
Assume that the superficial energy and entropy densities vanish. For sufficiently smooth traces and superficial fields, we postulate the following partwise jump relations at the interface, which are the integral form of the interfacial balance of mass, interfacial balance of linear momentum, interfacial balance of energy, and interfacial imbalance of entropy at the interface patch
\begin{equation}\label{eq:interface.laws}
\left\{
\begin{aligned}
& \int\limits_{\cl{I}} \jump{\jmath} \da_t = 0, \\[4pt]
& \int\limits_{\cl{I}} (\jmath \jump{\vel} - \jump{\br{T}} \bs{n}) \da_t = -\kappa_{\mathrm{m}}\int\limits_{\partial\cl{I}} \bsTs \bs{\nu} \ds_t, \\[4pt]
& \int\limits_{\cl{I}} (\jmath \jump{\varepsilon+\fr{1}{2}|\vel|^2} - \jump{\vel\cdot\br{T}\bs{n}} + \jump{\bs{q}} \cdot \bs{n}) \da_t = -\int\limits_{\partial\cl{I}} (\bsTs\bs{\nu}) \cdot \vels \ds_t + \int\limits_{\partial\cl{I}} \bsqs \cdot \bs{\nu} \ds_t, \\[4pt]
& \int\limits_{\cl{I}} \bigg(\jmath \jump{\eta} + \Big\llbracket\dfrac{\bs{q}}{\vartheta}\Big\rrbracket \cdot \bs{n}\bigg) \da_t \le \int\limits_{\partial\cl{I}} \dfrac{\bsqs \cdot \bs{\nu}}{\varthetas} \ds_t.
\end{aligned}
\right.
\end{equation}
\end{post}

To specialize the total energy relation, we use the product identities
\begin{equation}\label{eq:total.energy.product.identities}
\jump{\vel\cdot\br{T}\bs{n}}=\jump{\vel}\cdot\avg{\br{T}}\bs{n}+\avg{\vel}\cdot\jump{\br{T}}\bs{n} \qquad\text{and}\qquad \fr{1}{2}\jump{|\vel|^2}=\avg{\vel}\cdot\jump{\vel}.
\end{equation}
Using the momentum balance and the surface divergence theorem, we arrive at the local relations
\begin{equation}\label{eq:interface.laws.local}
\left\{
\begin{aligned}
&\jump{\jmath}=0, \\[4pt]
&\jmath\jump{\vel} - \jump{\br{T}}\bs{n} = -\kappa_{\mathrm{m}} \mskip2mu \Divs \bsTs, \\[4pt]
&\jmath\jump{\varepsilon} - \jump{\vel}\cdot\avg{\br{T}}\bs{n} + \jump{\bs{q}}\cdot\bs{n} = -\kappa_{\mathrm{m}}\bsTs\twovdots \mskip2mu \Grads\avg{\vel} -\kappa_{\mathrm{r}} \mskip2mu \Divs(\bsTs^{\trans} \bs{\varpi}) + \Divs\bsqs, \\[4pt]
&\jmath\jump{\eta} + \Big\llbracket\dfrac{\bs{q}}{\vartheta}\Big\rrbracket\cdot\bs{n} \le \mskip2mu \Divs\bigg(\dfrac{\bsqs}{\varthetas}\bigg).
\end{aligned}
\right.
\end{equation}

Next, we specialize the interface laws \eqref{eq:interface.laws.local} to impermeable interfaces. Since \(\bs{m}=-\bs{n}\), the normal mass flux may equivalently be written as \(\jmath = \varrho(\xi + \vel \cdot \bs{n})\). Thus, for positive one-sided densities,
\begin{align}\label{eq:impermeable}
\jmath=0 &\quad\Longleftrightarrow\quad \xi+\vel^+\cdot\bs{n}=0 \quad\text{and}\quad \xi+\vel^-\cdot\bs{n}=0, \nonumber\\[4pt]
\text{and hence}\qquad \jump{\vel\cdot\bs{n}}&=0.
\end{align}
Therefore, \(\bs{\varpi}=\jump{\vel}\), and
\begin{equation}\label{eq:surface.carrier.velocity.final}
\vels=\big(\fr{\kappa_{\mathrm{m}}}{2}+\kappa_{\mathrm{r}}\big)\vel^++\big(\fr{\kappa_{\mathrm{m}}}{2}-\kappa_{\mathrm{r}}\big)\vel^-.
\end{equation}

Let \(\br{T}=\br{S}-p\bs{1}\), with \(\br{S}\) being the nonhydrostatic stress tensor and \(p\) the thermodynamic pressure, and define the normal and tangential tractions by
\begin{equation}\label{eq:normal.tangential.tractions.def}
t_n \coloneqq \bs{n} \cdot \avg{\br{S}}\bs{n} \qquad\text{and}\qquad \bs{\tau} \coloneqq \br{P} \avg{\br{S}}\bs{n}.
\end{equation}
\begin{rmk}[Surface and edge tractions]
Expanding the prescribed edge power using \eqref{eq:surface.carrier.velocity.final}, we have that
\begin{equation}
(\bsTs\bs{\nu})\cdot\vels=((\fr{\kappa_{\mathrm{m}}}{2}+\kappa_{\mathrm{r}})\bsTs\bs{\nu})\cdot\vel^++((\fr{\kappa_{\mathrm{m}}}{2}-\kappa_{\mathrm{r}})\bsTs\bs{\nu})\cdot\vel^-.
\end{equation}
We represent these two contributions by defining the superficial stress tensors
\begin{equation}\label{eq:side.stress.definition}
\br{K}^+=(\fr{\kappa_{\mathrm{m}}}{2}+\kappa_{\mathrm{r}})\bsTs \qquad\text{and}\qquad \br{K}^-=(\fr{\kappa_{\mathrm{m}}}{2}-\kappa_{\mathrm{r}})\bsTs,
\end{equation}
where edge tractions \(\br{K}^{\pm}\bs{\nu}\) act on \(\vel^\pm\), respectively.

The bulk Cauchy stresses supply the surface tractions \(-\br{T}^+\bs{n}\) and \(\br{T}^-\bs{n}\). With \(\jmath=0\), the balance of linear momentum \eqref{eq:interface.laws.local}\(_2\) and the auxiliary stresses \eqref{eq:side.stress.definition} produce \(\br{T}^+\bs{n}-\mskip2mu \Divs\br{K}^+=\br{T}^-\bs{n}+\mskip2mu \Divs\br{K}^-\). Denoting this common traction by \(\bs{i}\), acting on the plus side with \(-\bs{i}\) acting on the minus side, we arrive at
\begin{equation}\label{eq:side.force.assignment}
-\br{T}^+\bs{n}+\mskip2mu \Divs\br{K}^++\bs{i}=\bs{0} \qquad\text{and}\qquad \br{T}^-\bs{n}+\mskip2mu \Divs\br{K}^--\bs{i}=\bs{0}.
\end{equation}
Taking the sum and half difference of \eqref{eq:side.force.assignment}, and using \eqref{eq:side.stress.definition}, yields the relations
\begin{equation}\label{eq:side.force.resultant}
\jump{\br{T}}\bs{n}=\kappa_{\mathrm{m}} \mskip2mu \Divs\bsTs \qquad\text{and}\qquad \bs{i}=\avg{\br{T}}\bs{n}-\kappa_{\mathrm{r}} \mskip2mu \Divs\bsTs.
\end{equation}
Thus, \(\br{P}\bs{i}=\bs{\tau}-\kappa_{\mathrm{r}}\br{P}\mskip2mu \Divs\bsTs\) is the effective tangential traction. The normal component of \(\bs{i}\) does no relative work under impermeability. Assuming that neither side transmits couples, balance of moments on each side requires \(\br{K}^{\pm}\) to be symmetric, consistently with the assumed symmetric tangential superficial stress \(\bsTs\). Balance of total moment constrains their sum \(\kappa_{\mathrm{m}}\bsTs\).

On exchanging the side labels, \(\bs{n}\), \(\bs{\varpi}\), \(\bs{i}\), \(\kappa_{\mathrm{m}}\), \(\bsTs\), and \(\vels\) reverse sign, while \(\kappa_{\mathrm{r}}\) remains unchanged. Thus, \(\br{K}^+\) and \(\br{K}^-\) exchange, \(\kappa_{\mathrm{m}}\bsTs\) remains unchanged, and \(\kappa_{\mathrm{r}}\bsTs\) reverses sign. The stretching tensor of \(\vels\) reverses with \(\bsTs\), preserving their contraction and edge power.
\end{rmk}

In Table \ref{tab:kinematic.fields}, we list different choices of \((\kappa_{\mathrm{m}},\kappa_{\mathrm{r}})\) and the resulting generalized superficial velocity \(\vels\). The pure-slip choice \((\kappa_{\mathrm{m}},\kappa_{\mathrm{r}})=(0,1)\) retains relative-slip edge power with zero surface traction jump. The choices \(\vels=\vel^+\) and \(\vels=\vel^-\) assign edge power to the velocity of the respective side. Fried \& Gurtin \cite[(7.4)]{Fri07} use the velocity of the side designated as the body for this power assignment.
\begin{table}[htbp]
\centering
\caption{Coefficients and corresponding generalized superficial velocities.}
\label{tab:kinematic.fields}
\begin{tabular}{ccc}
\(\kappa_{\mathrm{m}}\) & \(\phantom{-}\kappa_{\mathrm{r}}\) & \phantom{-} generalized superficial velocity \(\vels\) \\[4pt]
\hline
\(1\) & \(\phantom{-}0\) & \(\avg{\vel}\) \\[4pt]
\(0\) & \(\phantom{-}1\) & \(\bs{\varpi}\) \\[4pt]
\(1\) & \(\phantom{-}1\) & \(\avg{\vel}+\bs{\varpi}\) \\[4pt]
\(1\) & \(\phantom{-}\fr{1}{2}\) & \(\vel^+\) \\[4pt]
\(1\) & \(-\fr{1}{2}\) & \(\vel^-\) \\[4pt]
\end{tabular}
\end{table}

In Table \ref{tab:superficial.temperatures}, we list different choices of \(\alpha\) and the resulting generalized superficial temperature. The choices \(\varthetas=\vartheta^+\) and \(\varthetas=\vartheta^-\) use the temperature of the respective side in the superficial entropy flux \(\bsqs/\varthetas\). Fried \& Gurtin \cite[(7.6)]{Fri07} use the temperature of the side designated as the body in this flux.
\begin{table}[htbp]
\centering
\caption{Coefficients and corresponding generalized superficial temperatures.}
\label{tab:superficial.temperatures}
\begin{tabular}{cc}
\(\alpha\) & generalized superficial temperature \(\varthetas\) \\[4pt]
\hline
\(\phantom{+}0\) & \(\avg{\vartheta}\) \\[4pt]
\(+\fr{1}{2}\) & \(\vartheta^+\) \\[4pt]
\(-\fr{1}{2}\) & \(\vartheta^-\) \\[4pt]
\end{tabular}
\end{table}

\begin{lem}[Two-sided interfacial dissipation]\label{lem:two.sided.dissipation}
Consider a smooth impermeable interface with positive one-sided densities and absolute temperatures, and sufficiently smooth bulk traces and superficial fields. Let \(\kappa_{\mathrm{m}},\kappa_{\mathrm{r}}\in\bb{R}\) and \(\alpha\in[-\fr{1}{2},\fr{1}{2}]\) be arbitrary but fixed constants, and let the generalized superficial velocity and the generalized superficial temperature be respectively given by Definitions~\ref{set:generalized.superficial.velocity.field} and~\ref{set:generalized.superficial.temperature.field}. Suppose that the balances of mass, linear momentum, and energy in \eqref{eq:interface.laws.local} hold. Then, the interfacial Clausius--Duhem inequality is equivalent to
\begin{equation}\label{eq:interface.dissipation.general.temperature}
\cl{D}_{\scriptscriptstyle\cl{I}}=-(\bs{\tau}-\kappa_{\mathrm{r}}\br{P}\mskip2mu \Divs\bsTs)\cdot\bs{\varpi}+\bsTs\twovdots\mskip2mu \Grads\vels+(\jump{\bs{q}}-\varthetas\jump{\bs{q}/\vartheta})\cdot\bs{n}-\bsqs\cdot\mskip2mu \Grads\ln\varthetas\ge0,
\end{equation}
with the normal thermal contribution given by
\footnote{
For the arithmetic-mean and minus-side choices, the normal thermal contribution is
\begin{equation}\label{eq:normal.thermal.exchange.specializations}
(\jump{\bs{q}}-\varthetas\jump{\bs{q}/\vartheta})\cdot\bs{n}=\begin{cases}
\jump{\vartheta}\Big\langle\mskip-8.5mu\Big\langle\mskip-2mu\dfrac{\bs{q}}{\vartheta}\mskip-2mu\Big\rangle\mskip-8.5mu\Big\rangle\cdot\bs{n}, & \alpha=0,\quad \varthetas=\avg{\vartheta}, \\[4pt]
\jump{\vartheta}\dfrac{\bs{q}^+}{\vartheta^+}\cdot\bs{n}, & \alpha=-\fr{1}{2},\quad \varthetas=\vartheta^-.
\end{cases}
\end{equation}
Exchanging side labels gives the plus-side choice \(\alpha=\fr{1}{2}\).
}
\begin{equation}\label{eq:normal.thermal.exchange.family}
(\jump{\bs{q}}-\varthetas\jump{\bs{q}/\vartheta})\cdot\bs{n}=\jump{\vartheta}\bigg((\fr{1}{2}-\alpha)\dfrac{\bs{q}^+}{\vartheta^+}+(\fr{1}{2}+\alpha)\dfrac{\bs{q}^-}{\vartheta^-}\bigg)\cdot\bs{n}.
\end{equation}
\end{lem}
\begin{proof}
Subtracting \(\varthetas\) times \eqref{eq:interface.laws.local}\(_4\) from \eqref{eq:interface.laws.local}\(_3\) and using \(\br{T}=\br{S} - p \bs{1}\), we obtain
\begin{multline}\label{eq:interface.dissipation.preliminary}
\jmath(\jump{\varepsilon} - \varthetas\jump{\eta}) \ge \jump{\vel}\cdot\avg{\br{S}}\bs{n} - \avg{p}\jump{\vel} \cdot \bs{n} - \bigg(\jump{\bs{q}} - \varthetas\Big\llbracket\dfrac{\bs{q}}{\vartheta}\Big\rrbracket\bigg) \cdot \bs{n} \\[4pt]
-\kappa_{\mathrm{m}}\bsTs\twovdots \mskip2mu \Grads\avg{\vel} -\kappa_{\mathrm{r}} \mskip2mu \Divs(\bsTs^{\trans} \bs{\varpi}) + \Divs\bsqs - \varthetas \mskip2mu \Divs \bigg(\dfrac{\bsqs}{\varthetas}\bigg).
\end{multline}
For the generalized superficial temperature in Definition~\ref{set:generalized.superficial.temperature.field}, the specific free enthalpy (Gibbs free energy) \(\chi \coloneqq \varepsilon - \vartheta\eta + p/\varrho\) satisfies
\begin{equation}
\jump{\varepsilon} - \varthetas\jump{\eta} + \avg{p}\Big\llbracket\dfrac{1}{\varrho}\Big\rrbracket = \jump{\chi} + (\mskip-2mu\avg{\eta}-\alpha\jump{\eta})\jump{\vartheta} - \Big\langle\mskip-8mu\Big\langle \dfrac{1}{\varrho} \Big\rangle\mskip-8mu\Big\rangle \jump{p}.
\end{equation}
Using \(\jump{\vel}\cdot\bs{n}=\jmath\jump{1/\varrho}\) and expanding the surface divergences in \eqref{eq:interface.dissipation.preliminary} yields the interfacial free-enthalpy imbalance
\begin{multline}\label{eq:interface.free.enthalpy.imbalance}
\jmath\bigg(\jump{\chi} - \jump{p} \Big\langle\mskip-8mu\Big\langle \dfrac{1}{\varrho} \Big\rangle\mskip-8mu\Big\rangle + \jump{\vartheta}(\mskip-2mu\avg{\eta}-\alpha\jump{\eta})\bigg) \ge t_n\jump{\vel} \cdot \bs{n} + \bs{\tau} \cdot \jump{\vel} - \bigg(\jump{\bs{q}} - \varthetas \Big\llbracket\dfrac{\bs{q}}{\vartheta}\Big\rrbracket\bigg) \cdot \bs{n} \\[4pt]
-\kappa_{\mathrm{r}}\bs{\varpi} \cdot \mskip2mu \Divs \bsTs - \bsTs \twovdots \mskip2mu \Grads \vels + \bsqs \cdot \mskip2mu \Grads\ln\varthetas.
\end{multline}

Using \eqref{eq:impermeable}, the interfacial laws of linear momentum, energy, and entropy in \eqref{eq:interface.laws.local} specialize to
\begin{equation}\label{eq:impermeable.interface.laws.local}
\left\{
\begin{aligned}
&\jump{\br{T}}\bs{n} -\kappa_{\mathrm{m}} \mskip2mu \Divs \bsTs = \bs{0}, \\[4pt]
&\jump{\vel}\cdot\avg{\br{T}}\bs{n} - \jump{\bs{q}}\cdot\bs{n} -\kappa_{\mathrm{m}}\bsTs\twovdots \mskip2mu \Grads\avg{\vel} -\kappa_{\mathrm{r}} \mskip2mu \Divs(\bsTs^{\trans} \bs{\varpi}) + \Divs\bsqs = 0, \\[4pt]
&- \Big\llbracket\dfrac{\bs{q}}{\vartheta}\Big\rrbracket\cdot\bs{n} + \Divs\bigg(\dfrac{\bsqs}{\varthetas}\bigg) \ge 0.
\end{aligned}
\right.
\end{equation}
Additionally, under impermeability, \(\jmath=0\) and \(\jump{\vel}=\bs{\varpi}\), so \eqref{eq:interface.free.enthalpy.imbalance} produces \eqref{eq:interface.dissipation.general.temperature}. The calculation is reversible because \(\varthetas>0\). Expanding the heat-flux jumps and using \(\vartheta^+-\varthetas=(\fr{1}{2}-\alpha)\jump{\vartheta}\) and \(\varthetas-\vartheta^-=(\fr{1}{2}+\alpha)\jump{\vartheta}\) gives \eqref{eq:normal.thermal.exchange.family}. Substituting \(\alpha=0\) and \(\alpha=-\fr{1}{2}\) gives \eqref{eq:normal.thermal.exchange.specializations}.
\end{proof}

Under an exchange of side labels, \(\alpha\) changes sign so that the prescribed scalar \(\varthetas\) is unchanged. The fluid--structure coupling conditions below use the arithmetic mean, that is, \(\alpha=0\), and the wall laws use the gas-side temperature when \(\alpha=-\fr{1}{2}\). For unequal temperature traces and \(\bsqs\ne\bs{0}\), these prescriptions give different superficial entropy fluxes \(\bsqs/\varthetas\). For continuous temperature and vanishing superficial stress and superficial heat flux, \eqref{eq:interface.dissipation.general.temperature} at \(\alpha=0\) specializes to the zero-mass-flux case of Fried's dissipation inequality \cite[(3.21)]{Fri95}, with the normal convention reversed. Dascalu \& Danescu \cite{Das02} use the arithmetic mean of the temperature traces to express interfacial dissipation in their finite-strain formulation with continuous motion. Fried \& Shen \cite{Fri99} use the harmonic mean in their two-sided formulation, and Danescu \cite{Dan04} treats both choices through a positive equivalent interfacial temperature.\footnote{In (35)--(36) of Danescu \cite{Dan04}, the equivalent temperature enters the entropy carried across the migrating boundary of a surface patch. Here, the generalized superficial temperature relates the superficial heat flux \(\bsqs\) to its associated entropy flux \(\bsqs/\varthetas\).} For an impermeable interface with vanishing superficial stress and superficial heat flux, the interfacial energy balance provides the following: at \(\alpha=0\), the dissipation in \eqref{eq:interface.dissipation.general.temperature} equals that of Fried \& Shen in their (3.27) multiplied by \((\vartheta^++\vartheta^-)^2/(4\vartheta^+\vartheta^-) > 0\). Thus, the two inequalities impose the same entropy restriction for finite temperature jumps. At \(\alpha=0\), the present temperature-jump law relates the temperature jump to the mean normal entropy flux. In (4.21), Fried \& Shen relate the temperature jump divided by the arithmetic mean temperature to the mean normal heat flux.

Additionally, because the constitutive relations involving \(\Divs\bsTs\) and \(\Divs\bsqs\) define a differential system along the interface, appropriate edge conditions are required when the physical interface has a boundary. No such conditions arise for a smooth closed interface. In the absence of edge traction and edge heat flux, the natural homogeneous conditions are
\begin{equation}\label{eq:interface.edge.conditions}
\bsTs\bs{\nu} = \bs{0} \qquad\text{and}\qquad \bsqs\cdot\bs{\nu} = 0, \qquad\text{on } \partial\srf_t.
\end{equation}
More general edge traction and heat-flux data may instead be prescribed.

\subsection{Two-Sided Coupled Slip and Temperature-Jump Laws}

A sufficient set of thermodynamically admissible interfacial constitutive relations satisfying the dissipation inequality \eqref{eq:interface.dissipation.general.temperature}, with \(\varthetas\) given by \eqref{eq:superficial.temperature.family}, takes the form
\begin{equation}\label{eq:two.sided.coupled.surface.law}
\left\{
\begin{aligned}
&\begin{pmatrix} -\bs{\varpi} \\[4pt]
-\bsqs \end{pmatrix}=\begin{pmatrix} L_{\tau\tau} & L_{\tau\vartheta} \\[4pt]
L_{\vartheta\tau} & L_{\vartheta\vartheta} \end{pmatrix}\begin{pmatrix} \bs{\tau} - \kappa_{\mathrm{r}}\br{P}\mskip2mu \Divs\bsTs \\[4pt]
\mskip2mu \Grads\ln\varthetas \end{pmatrix}, \\[4pt]
&L_{\tau\tau}\ge0,\qquad L_{\vartheta\vartheta}\ge0,\qquad \det(\sym L) = L_{\tau\tau}L_{\vartheta\vartheta} - \fr{1}{4}(L_{\tau\vartheta}+L_{\vartheta\tau})^2 \ge 0, \\[4pt]
&\bsTs\twovdots \mskip2mu \Grads\vels \ge 0, \\[4pt]
&\jump{\vartheta} \bigg((\fr{1}{2}-\alpha)\dfrac{\bs{q}^+}{\vartheta^+}+(\fr{1}{2}+\alpha)\dfrac{\bs{q}^-}{\vartheta^-}\bigg) \cdot \bs{n} \ge 0.
\end{aligned}
\right.
\end{equation}
Defining the stretching tensor of the generalized superficial velocity and the interface dimension \(d_s\) by
\begin{equation}\label{eq:surface.carrier.strain.rate}
\br{D}_{\mskip-3mu\scriptscriptstyle\srf}=\fr{1}{2}\br{P}\big(\Grads\vels+(\Grads\vels)^{\trans}\big)\br{P},\qquad\text{with } d_s\coloneqq\tr\br{P},
\end{equation}
the superficial stress is prescribed by the constitutive relation
\begin{equation}\label{eq:surface.stress.closure}
\bsTs = 2 \mu_s \br{D}_{\mskip-3mu\scriptscriptstyle\srf} + \lambda_s (\tr\br{D}_{\mskip-3mu\scriptscriptstyle\srf})\br{P}, \qquad\text{where } \mu_s \ge 0, \qquad \lambda_s + \dfrac{2\mu_s}{d_s} \ge 0.
\end{equation}
Moreover, the tangential slip velocity and the superficial heat flux are given by the coupled constitutive relations
\begin{equation}\label{eq:two.sided.coupled.slip.heatflux.closure}
\bs{\varpi} = -L_{\tau\tau} (\bs{\tau} - \kappa_{\mathrm{r}}\br{P}\mskip2mu \Divs\bsTs) - L_{\tau\vartheta} \mskip2mu \Grads\ln\varthetas \qquad\text{and}\qquad \bsqs = -L_{\vartheta\tau} (\bs{\tau} - \kappa_{\mathrm{r}}\br{P}\mskip2mu \Divs\bsTs) - L_{\vartheta\vartheta} \mskip2mu \Grads\ln\varthetas,
\end{equation}
while the temperature jump is given by the constitutive relation
\begin{equation}\label{eq:temperature.jump.closure}
\vartheta^+ - \vartheta^- = \ell_q^{\scriptscriptstyle\cl{I}} \bigg((\fr{1}{2}-\alpha)\dfrac{\bs{q}^+}{\vartheta^+}+(\fr{1}{2}+\alpha)\dfrac{\bs{q}^-}{\vartheta^-}\bigg) \cdot \bs{n}, \qquad\text{with } \ell_q^{\scriptscriptstyle\cl{I}} \ge 0.
\end{equation}
Under an exchange of side labels, the off-diagonal mobility coefficients \(L_{\tau\vartheta}\) and \(L_{\vartheta\tau}\) reverse sign, while the diagonal coefficients, viscosities, and scalar thermal resistance remain unchanged. The effective tangential traction and slip reverse, while \(\bsqs\) and \(\Grads\ln\varthetas\) remain unchanged.

\begin{thm}[Admissible two-sided interface conditions]\label{thm:two.sided.admissibility}
Consider a smooth impermeable interface with positive one-sided densities and absolute temperatures, and sufficiently smooth bulk traces and superficial fields. Let \(\kappa_{\mathrm{m}},\kappa_{\mathrm{r}}\in\bb{R}\) and \(\alpha\in[-\fr{1}{2},\fr{1}{2}]\) be arbitrary but fixed constants, and let the generalized superficial velocity and temperature be given by Definitions~\ref{set:generalized.superficial.velocity.field} and~\ref{set:generalized.superficial.temperature.field}, respectively. Suppose that the momentum and energy balances \eqref{eq:impermeable.interface.laws.local}\(_{1,2}\) hold. Then, the constitutive laws \eqref{eq:surface.stress.closure}, \eqref{eq:two.sided.coupled.slip.heatflux.closure}, and \eqref{eq:temperature.jump.closure}, with \(\sym L\) positive semidefinite, \(\mu_s\ge0\), \(\lambda_s+2\mu_s/d_s\ge0\), and \(\ell_q^{\scriptscriptstyle\cl{I}}\ge0\), ensure \(\cl{D}_{\scriptscriptstyle\cl{I}}\ge0\) and hence the interfacial Clausius--Duhem inequality \eqref{eq:impermeable.interface.laws.local}\(_3\).
\end{thm}
\begin{proof}
The superficial stress law \eqref{eq:surface.stress.closure} yields
\begin{equation}
\bsTs\twovdots \mskip2mu \Grads\vels = 2 \mu_s |\br{D}_{\mskip-3mu\scriptscriptstyle\srf}|^2 + \lambda_s (\tr\br{D}_{\mskip-3mu\scriptscriptstyle\srf})^2 \ge 0.
\end{equation}
Decomposing \(\br{D}_{\mskip-3mu\scriptscriptstyle\srf}\) into its surface deviatoric and surface spherical parts shows that the coefficient of \((\tr\br{D}_{\mskip-3mu\scriptscriptstyle\srf})^2\) is \(\lambda_s+2\mu_s/d_s\). For a two-dimensional surface embedded in the three-dimensional space, \(d_s=2\), and the last condition in \eqref{eq:surface.stress.closure} reduces to \(\lambda_s+\mu_s\ge0\). The coupled slip and superficial heat flux laws \eqref{eq:two.sided.coupled.surface.law}\(_1\) give
\begin{multline}
- (\bs{\tau} - \kappa_{\mathrm{r}}\br{P}\mskip2mu \Divs\bsTs) \cdot \bs{\varpi} - \bsqs\cdot\mskip2mu \Grads\ln\varthetas = \\[4pt]
L_{\tau\tau}|\bs{\tau} - \kappa_{\mathrm{r}}\br{P}\mskip2mu \Divs\bsTs|^2 + (L_{\tau\vartheta} + L_{\vartheta\tau}) (\bs{\tau} - \kappa_{\mathrm{r}}\br{P}\mskip2mu \Divs\bsTs) \cdot \mskip2mu \Grads\ln\varthetas + L_{\vartheta\vartheta}|\mskip2mu \Grads\ln\varthetas|^2 \ge0.
\end{multline}
Lastly, the temperature-jump law \eqref{eq:temperature.jump.closure} and \eqref{eq:normal.thermal.exchange.family} give
\begin{equation}
(\jump{\bs{q}}-\varthetas\jump{\bs{q}/\vartheta}) \cdot \bs{n} = \ell_q^{\scriptscriptstyle\cl{I}} \bigg|\bigg((\fr{1}{2}-\alpha)\dfrac{\bs{q}^+}{\vartheta^+}+(\fr{1}{2}+\alpha)\dfrac{\bs{q}^-}{\vartheta^-}\bigg) \cdot \bs{n}\bigg|^2 \ge 0.
\end{equation}
The three nonnegative contributions imply \(\cl{D}_{\scriptscriptstyle\cl{I}}\ge0\), and Lemma \ref{lem:two.sided.dissipation} yields the interfacial imbalance of entropy.
\end{proof}

\begin{cor}[Arithmetic-mean superficial temperature]\label{cor:two.sided.mean.temperature}
Under the hypotheses of Theorem~\ref{thm:two.sided.admissibility} with \(\alpha=0\), the generalized superficial temperature is \(\varthetas=\avg{\vartheta}\). The constitutive laws then satisfy \eqref{eq:interface.dissipation.general.temperature} with the arithmetic-mean thermal contribution in \eqref{eq:normal.thermal.exchange.specializations}. The coupled laws in \eqref{eq:two.sided.coupled.slip.heatflux.closure} then involve \(\Grads\ln\avg{\vartheta}\), and \eqref{eq:temperature.jump.closure} reduces to
\begin{equation}
\vartheta^+-\vartheta^-=\ell_q^{\scriptscriptstyle\cl{I}} \Big\langle\mskip-8.5mu\Big\langle\mskip-2mu\dfrac{\bs{q}}{\vartheta}\mskip-2mu\Big\rangle\mskip-8.5mu\Big\rangle\cdot\bs{n}.
\end{equation}
\end{cor}
\begin{proof}
At \(\alpha=0\), the two weights in \eqref{eq:normal.thermal.exchange.family} both equal \(\fr{1}{2}\), and Theorem~\ref{thm:two.sided.admissibility} gives the result.
\end{proof}

\subsection{Fluid--Structure Interaction Conditions}

Letting \(\cl{I}\) denote the interface between a fluid and a deformable solid, we can apply the preceding interfacial laws to derive thermodynamically admissible coupling conditions at the fluid--structure interface. We use the arithmetic-mean specialization \(\alpha=0\) from Corollary~\ref{cor:two.sided.mean.temperature}. In this case, the plus side of the interface corresponds to the solid and the minus side corresponds to the fluid. That is, the unit normal points from the solid to the fluid. Thus, we have
\begin{equation}\label{eq:fsi.jumps}
\jump{\vel} = \vel^{\mathrm{s}} - \vel^{\mathrm{f}}, \qquad \jump{\vartheta} = \vartheta^{\mathrm{s}} - \vartheta^{\mathrm{f}}, \qquad\text{and}\qquad \jump{\br{T}} = \br{T}^{\mathrm{s}} - \br{T}^{\mathrm{f}},
\end{equation}
so that \(\bs{\varpi}=\br{P}(\vel^{\mathrm{s}}-\vel^{\mathrm{f}})\). Here, the superscripts \(\mathrm{s}\) and \(\mathrm{f}\) denote the solid and fluid sides of the interface, respectively. Moreover, \(\br{T}^\mathrm{s} = \br{S}^{\mathrm{s}} - p^{\mathrm{s}} \bs{1}\) and \(\br{T}^{\mathrm{f}} = \br{S}^{\mathrm{f}} - p^{\mathrm{f}} \bs{1}\) are the Cauchy stress tensors in the solid and fluid, respectively. From \eqref{eq:two.sided.coupled.slip.heatflux.closure}, we have that the tangential slip velocity and the superficial heat flux at the fluid--structure interface are respectively given by
\begin{equation}\label{eq:coupled.slip.fsi.closure}
\br{P}(\vel^{\mathrm{f}} - \vel^{\mathrm{s}}) = L_{\tau\tau}(\fr{1}{2}\br{P}(\br{S}^{\mathrm{s}} + \br{S}^{\mathrm{f}})\bs{n} - \kappa_{\mathrm{r}}\br{P}\mskip2mu \Divs\bsTs) + L_{\tau\vartheta} \mskip2mu \Grads\ln(\vartheta^\mathrm{s} + \vartheta^\mathrm{f}),
\end{equation}
and
\begin{equation}\label{eq:coupled.heatflux.fsi.closure}
\bsqs = -L_{\vartheta\tau} (\fr{1}{2}\br{P}(\br{S}^{\mathrm{s}} + \br{S}^{\mathrm{f}})\bs{n} - \kappa_{\mathrm{r}}\br{P}\mskip2mu \Divs\bsTs) - L_{\vartheta\vartheta} \mskip2mu \Grads\ln(\vartheta^\mathrm{s} + \vartheta^\mathrm{f}).
\end{equation}
In view of \eqref{eq:temperature.jump.closure} for the temperature jump at the fluid--structure interface, we have that
\begin{equation}\label{eq:temperature.jump.fsi.closure}
\vartheta^\mathrm{s} - \vartheta^\mathrm{f} = \dfrac{\ell_q^{\scriptscriptstyle\cl{I}}}{2} \bigg(\dfrac{\bs{q}^\mathrm{s}}{\vartheta^\mathrm{s}} + \dfrac{\bs{q}^\mathrm{f}}{\vartheta^\mathrm{f}}\bigg) \cdot \bs{n}.
\end{equation}
Lastly, the superficial stress at the fluid--structure interface is given by
\begin{equation}\label{eq:surface.stress.fsi.closure}
\bsTs = 2 \mu_s \br{D}_{\mskip-3mu\scriptscriptstyle\srf} + \lambda_s (\tr\br{D}_{\mskip-3mu\scriptscriptstyle\srf})\br{P}, \qquad\text{with } \mu_s \ge 0 \qquad\text{and}\qquad \lambda_s + \dfrac{2\mu_s}{d_s} \ge 0,
\end{equation}
with
\begin{equation}
\br{D}_{\mskip-3mu\scriptscriptstyle\srf} = \fr{1}{2}\br{P}(\Grads\vels+(\Grads\vels)^{\trans})\br{P},\qquad\text{where } \vels=(\fr{\kappa_{\mathrm{m}}}{2}+\kappa_{\mathrm{r}})\vel^{\mathrm{s}}+(\fr{\kappa_{\mathrm{m}}}{2}-\kappa_{\mathrm{r}})\vel^{\mathrm{f}}.
\end{equation}
These constitutive conditions are supplemented by the interfacial balance of linear momentum \eqref{eq:impermeable.interface.laws.local}\(_1\) and the interfacial balance of energy \eqref{eq:impermeable.interface.laws.local}\(_2\), which specialize to
\begin{equation}\label{eq:fsi.interface.balance.laws}
\left\{
\begin{aligned}
&(\br{T}^\mathrm{s}-\br{T}^\mathrm{f})\bs{n} -\kappa_{\mathrm{m}} \mskip2mu \Divs \bsTs = \bs{0}, \\[4pt]
&\fr{1}{2}(\vel^\mathrm{s}-\vel^\mathrm{f})\cdot(\br{T}^\mathrm{s}+\br{T}^\mathrm{f})\bs{n} - (\bs{q}^\mathrm{s}-\bs{q}^\mathrm{f})\cdot\bs{n} -\fr{\kappa_{\mathrm{m}}}{2}\bsTs\twovdots \mskip2mu \Grads(\vel^\mathrm{s}+\vel^\mathrm{f}) - \kappa_{\mathrm{r}} \mskip2mu \Divs(\bsTs^{\trans}(\vel^\mathrm{s}-\vel^\mathrm{f})) + \Divs\bsqs = 0.
\end{aligned}
\right.
\end{equation}
Equations \eqref{eq:coupled.slip.fsi.closure}--\eqref{eq:surface.stress.fsi.closure} and the interfacial balance laws \eqref{eq:fsi.interface.balance.laws} form the two-sided fluid--structure interaction conditions: both traces enter the constitutive response, and the resulting laws couple the fluid and solid through the exchange of linear momentum and heat, together with superficial momentum and heat redistribution. These are, in turn, supplemented by the full impermeability condition \eqref{eq:impermeable}.

\section{One-Sided Interface Conditions: Nonequilibrium Boundary Conditions}\label{sc:boundary.conditions}

Here, we identify the interface \(\cl{I}\) as the wall boundary \(\cl{W}\). We now specialize the same interfacial balances to a prescribed adjoining medium, with the plus side corresponding to the wall and the minus side to the gas. We set \(\alpha=-\fr{1}{2}\) in \eqref{eq:superficial.temperature.family}, so that \(\varthetas=\vartheta^-\) and the superficial entropy flux is \(\bsqs/\vartheta^-\), that is, the entropy flux is evaluated at the gas side temperature. The unit normal points from the wall to the fluid, and the jump quantities are
\begin{equation}
\jump{\vel} = \vel^{\mathrm{wall}} - \vel, \qquad \jump{\vartheta} = \vartheta^{\mathrm{wall}} - \vartheta, \qquad\text{and}\qquad \jump{\br{T}} = \br{T}^{\mathrm{wall}} - \br{T}.
\end{equation}
Here, \(\vel^{\mathrm{wall}}\), \(\vartheta^{\mathrm{wall}}\), and \(\br{T}^{\mathrm{wall}} \coloneqq \br{S}^{\mathrm{wall}} - p^{\mathrm{wall}} \bs{1}\) are the velocity, temperature, and wall-side Cauchy-stress trace, respectively, and \(\bs{q}^{\mathrm{wall}}\) denotes the wall-side heat flux.

Next, we define the slip velocity by
\begin{equation}\label{eq:boundary.slip.velocity.def}
\bs{u}^{\mathrm{slip}} \coloneqq -\bs{\varpi} = - \br{P}\jump{\vel} = \br{P}(\vel - \vel^{\mathrm{wall}}).
\end{equation}
For an impermeable wall, we have that the generalized superficial velocity \(\vels=\fr{\kappa_{\mathrm{m}}}{2}(\vel^{\mathrm{wall}}+\vel)+\kappa_{\mathrm{r}}\bs{\varpi}=\kappa_{\mathrm{m}}\vel^{\mathrm{wall}}+(\kappa_{\mathrm{r}}-\fr{\kappa_{\mathrm{m}}}{2})\bs{\varpi}\).

\begin{lem}[One-sided wall dissipation]\label{lem:wall.dissipation}
Consider a smooth impermeable wall with positive wall and gas temperatures, positive gas density, and sufficiently smooth traces and superficial fields. Let \(\kappa_{\mathrm{m}},\kappa_{\mathrm{r}}\in\bb{R}\) be arbitrary but fixed constants, and set \(\alpha=-\fr{1}{2}\). Let the generalized superficial velocity and temperature be given by Definitions~\ref{set:generalized.superficial.velocity.field} and~\ref{set:generalized.superficial.temperature.field}, respectively, so that \(\varthetas=\vartheta^-=\vartheta\). Suppose that the interfacial momentum and energy balances in \eqref{eq:interface.laws.local} hold. Then, the interfacial Clausius--Duhem inequality is equivalent to the one-sided wall dissipation inequality
\begin{equation}\label{eq:wall.dissipation}
\cl{D}_{\scriptscriptstyle\cl{W}} = \br{P} (\br{S} \bs{n} + (\fr{\kappa_{\mathrm{m}}}{2}-\kappa_{\mathrm{r}}) \mskip2mu \Divs \bsTs) \cdot \bs{u}^{\mathrm{slip}} + \bsTs \twovdots \mskip2mu \Grads \vels + (\vartheta^{\mathrm{wall}} - \vartheta)\dfrac{\bs{q}^{\mathrm{wall}}}{\vartheta^{\mathrm{wall}}} \cdot \bs{n} -\bsqs \cdot \mskip2mu \Grads\ln\vartheta \ge 0.
\end{equation}
\end{lem}
\begin{proof}
Under impermeability, \(\jmath=0\), and the calculation in the proof of Lemma~\ref{lem:two.sided.dissipation} gives \eqref{eq:interface.dissipation.general.temperature}. With \eqref{eq:impermeable.interface.laws.local} specialized to the wall, the interfacial laws of linear momentum and energy specialize to
\begin{equation}\label{eq:impermeable.interface.laws.local.wall}
\left\{
\begin{aligned}
&(\br{T}^{\mathrm{wall}} - \br{T}) \bs{n} -\kappa_{\mathrm{m}} \mskip2mu \Divs \bsTs = \bs{0}, \\[4pt]
&\fr{1}{2}(\vel^{\mathrm{wall}} - \vel) \cdot (\br{T}^{\mathrm{wall}} + \br{T})\bs{n} - (\bs{q}^{\mathrm{wall}} - \bs{q}) \cdot \bs{n} -\kappa_{\mathrm{m}}\bsTs\twovdots \mskip2mu \Grads\big(\fr{1}{2}(\vel^{\mathrm{wall}}+\vel)\big) -\kappa_{\mathrm{r}} \mskip2mu \Divs(\bsTs^{\trans} \bs{\varpi}) + \Divs\bsqs = 0,
\end{aligned}
\right.
\end{equation}
while \eqref{eq:interface.dissipation.general.temperature}, with the \(\alpha=-\fr{1}{2}\) thermal contribution in \eqref{eq:normal.thermal.exchange.specializations} and \(\bs{u}^{\mathrm{slip}}=-\bs{\varpi}\), becomes
\begin{equation}\label{eq:wall.dissipation.preliminary}
\cl{D}_{\scriptscriptstyle\cl{W}} = (\bs{\tau} - \kappa_{\mathrm{r}}\br{P}\mskip2mu \Divs\bsTs) \cdot \bs{u}^{\mathrm{slip}} + \bsTs \twovdots \mskip2mu \Grads \vels + (\vartheta^{\mathrm{wall}} - \vartheta)\dfrac{\bs{q}^{\mathrm{wall}}}{\vartheta^{\mathrm{wall}}} \cdot \bs{n} -\bsqs \cdot \mskip2mu \Grads\ln\vartheta \ge 0.
\end{equation}

Since \(\br{P} \bs{n} = \bs{0}\), we have that \(\br{P} \br{T} \bs{n} = \br{P} \br{S} \bs{n}\) and \(\br{P} \br{T}^{\mathrm{wall}} \bs{n} = \br{P} \br{S}^{\mathrm{wall}} \bs{n}\), and, therefore
\begin{equation}
\bs{\tau} - \kappa_{\mathrm{r}}\br{P}\mskip2mu \Divs\bsTs = \fr{1}{2}\br{P}(\br{S}^{\mathrm{wall}}+\br{S})\bs{n}-\kappa_{\mathrm{r}}\br{P}\mskip2mu \Divs\bsTs.
\end{equation}
Taking the tangential component of \eqref{eq:impermeable.interface.laws.local.wall}\(_1\), we arrive at
\begin{equation}
\br{P} \br{S}^{\mathrm{wall}} \bs{n} = \br{P} (\br{S} \bs{n} + \kappa_{\mathrm{m}} \mskip2mu \Divs \bsTs).
\end{equation}
Thus, the slip traction at the wall can be expressed as
\begin{equation}\label{eq:wall.effective.traction}
\bs{\tau} - \kappa_{\mathrm{r}}\br{P}\mskip2mu \Divs\bsTs = \br{P} (\br{S} \bs{n} + (\fr{\kappa_{\mathrm{m}}}{2}-\kappa_{\mathrm{r}}) \mskip2mu \Divs \bsTs),
\end{equation}
and substituting this expression into \eqref{eq:wall.dissipation.preliminary} yields \eqref{eq:wall.dissipation}. Under the balance laws, the calculation is reversible because \(\vartheta>0\), establishing the equivalence.
\end{proof}
Under special conditions, in (8.2) Fried \& Gurtin \cite{Fri07} obtained an analogous expression to \eqref{eq:wall.dissipation.preliminary}.

\subsection{One-Sided Coupled Slip and Temperature-Jump Laws}

A sufficient set of thermodynamically admissible interfacial constitutive relations satisfying the dissipation inequality \eqref{eq:wall.dissipation} takes the form
\begin{equation}\label{eq:one.sided.coupled.surface.law}
\left\{
\begin{aligned}
&
\begin{pmatrix}
\bs{u}^{\mathrm{slip}} \\[4pt]
-\bsqs
\end{pmatrix}
=
\begin{pmatrix}
L_{\tau\tau} & L_{\tau\vartheta} \\[4pt]
L_{\vartheta\tau} & L_{\vartheta\vartheta}
\end{pmatrix}
\begin{pmatrix}
\br{P} (\br{S} \bs{n} + (\fr{\kappa_{\mathrm{m}}}{2}-\kappa_{\mathrm{r}}) \mskip2mu \Divs \bsTs) \\[4pt]
\mskip2mu \Grads\ln\vartheta
\end{pmatrix},
\\[4pt]
&
L_{\tau\tau}\ge0,\qquad
L_{\vartheta\vartheta}\ge0,\qquad
\det(\sym L) = L_{\tau\tau}L_{\vartheta\vartheta} - \fr{1}{4}(L_{\tau\vartheta}+L_{\vartheta\tau})^2 \ge 0,
\\[4pt]
&
\bsTs\twovdots \mskip2mu \Grads\vels \ge 0,
\\[4pt]
&
(\vartheta^{\mathrm{wall}} - \vartheta) \dfrac{\bs{q}^{\mathrm{wall}}}{\vartheta^{\mathrm{wall}}} \cdot \bs{n} \ge 0.
\end{aligned}
\right.
\end{equation}
We adopt the superficial stress as
\begin{equation}\label{eq:surface.stress.closure.one.sided}
\bsTs = 2 \mu_s \br{D}_{\mskip-3mu\scriptscriptstyle\srf} + \lambda_s (\tr\br{D}_{\mskip-3mu\scriptscriptstyle\srf})\br{P}, \qquad\text{where } \mu_s \ge 0, \qquad \lambda_s + \dfrac{2\mu_s}{d_s} \ge 0,
\end{equation}
and
\begin{equation}
\br{D}_{\mskip-3mu\scriptscriptstyle\srf} = \br{P}\sym(\Grads(\kappa_{\mathrm{m}}\vel^{\mathrm{wall}}+(\kappa_{\mathrm{r}}-\fr{\kappa_{\mathrm{m}}}{2})\bs{\varpi}))\br{P}.
\end{equation}
For rigid wall motion, we have that \(\br{P}\sym(\Grads\vel^{\mathrm{wall}})\br{P}=\bs{0}\) and defining the relative-slip stretching tensor \(\br{D}_{\mskip-3mu\scriptscriptstyle\srf}^{\varpi}\) gives the reduction
\begin{equation}\label{eq:rigid.wall.surface.stress.reduction}
\left\{
\begin{aligned}
&\br{D}_{\mskip-3mu\scriptscriptstyle\srf}^{\varpi}\coloneqq\br{P}\sym(\Grads\bs{\varpi})\br{P},\qquad\text{where } \br{D}_{\mskip-3mu\scriptscriptstyle\srf}=(\kappa_{\mathrm{r}}-\fr{\kappa_{\mathrm{m}}}{2})\br{D}_{\mskip-3mu\scriptscriptstyle\srf}^{\varpi}, \\[4pt]
&\bsTs=(\kappa_{\mathrm{r}}-\fr{\kappa_{\mathrm{m}}}{2})(2\mu_s\br{D}_{\mskip-3mu\scriptscriptstyle\srf}^{\varpi}+\lambda_s(\tr\br{D}_{\mskip-3mu\scriptscriptstyle\srf}^{\varpi})\br{P}), \\[4pt]
&\bsTs\twovdots \mskip2mu \Grads\vels=(\kappa_{\mathrm{r}}-\fr{\kappa_{\mathrm{m}}}{2})^2(2\mu_s|\br{D}_{\mskip-3mu\scriptscriptstyle\srf}^{\varpi}|^2+\lambda_s(\tr\br{D}_{\mskip-3mu\scriptscriptstyle\srf}^{\varpi})^2)\ge0.
\end{aligned}
\right.
\end{equation}
For rigid wall motion with \(\kappa_{\mathrm{r}}=\kappa_{\mathrm{m}}/2\), the stretching tensor of the generalized superficial velocity and the viscous superficial stress vanish. The choice \((\kappa_{\mathrm{m}},\kappa_{\mathrm{r}})=(0,1)\) recovers the slip gradient stress law. The slip velocity and the superficial heat flux are given by the coupled constitutive relations
\begin{equation}\label{eq:one.sided.coupled.slip.heatflux.closure}
\left\{
\begin{aligned}
\bs{u}^{\mathrm{slip}} &= L_{\tau\tau} \br{P} (\br{S} \bs{n} + (\fr{\kappa_{\mathrm{m}}}{2}-\kappa_{\mathrm{r}}) \mskip2mu \Divs \bsTs) + L_{\tau\vartheta} \mskip2mu \Grads\ln\vartheta, \\[4pt]
\bsqs &= -L_{\vartheta\tau} \br{P} (\br{S} \bs{n} + (\fr{\kappa_{\mathrm{m}}}{2}-\kappa_{\mathrm{r}}) \mskip2mu \Divs \bsTs) - L_{\vartheta\vartheta} \mskip2mu \Grads\ln\vartheta.
\end{aligned}
\right.
\end{equation}
Using the tangential component of the momentum balance \eqref{eq:impermeable.interface.laws.local.wall}\(_1\), we rewrite the first term in the energy balance \eqref{eq:impermeable.interface.laws.local.wall}\(_2\) as
\begin{equation}\label{eq:slip.power.correction}
\fr{1}{2}(\vel^{\mathrm{wall}} - \vel) \cdot (\br{T}^{\mathrm{wall}} + \br{T})\bs{n} = - \bs{u}^{\mathrm{slip}} \cdot \br{P} (\br{S} \bs{n} + \fr{\kappa_{\mathrm{m}}}{2} \mskip2mu \Divs \bsTs),
\end{equation}
and substitution into the energy balance gives the normal heat flux on the wall side as
\begin{equation}\label{eq:wall.heatflux}
\bs{q}^{\mathrm{wall}} \cdot \bs{n} = \bs{q}\cdot\bs{n} -\kappa_{\mathrm{m}}\bsTs\twovdots \mskip2mu \Grads\big(\fr{1}{2}(\vel^{\mathrm{wall}}+\vel)\big) -\kappa_{\mathrm{r}} \mskip2mu \Divs(\bsTs^{\trans}\bs{\varpi}) + \Divs\bsqs - \bs{u}^{\mathrm{slip}} \cdot \br{P} (\br{S}\bs{n} + \fr{\kappa_{\mathrm{m}}}{2}\mskip2mu \Divs\bsTs).
\end{equation}
We therefore define the effective normal heat flux at the wall, given by \eqref{eq:wall.heatflux}, as
\begin{equation}\label{eq:qeff.wall.definition}
q_{\mathrm{eff}}^{\mathrm{wall}} \coloneqq \bs{q}^{\mathrm{wall}}\cdot\bs{n},
\end{equation}
and prescribe the temperature jump in terms of the effective normal heat flux by
\begin{equation}\label{eq:one.sided.temperature.jump.general}
\vartheta^{\mathrm{wall}}-\vartheta = \ell_q^{\scriptscriptstyle\cl{W}} \mskip2mu q_{\mathrm{eff}}^{\mathrm{wall}}, \qquad\text{with } \ell_q^{\scriptscriptstyle\cl{W}} \ge 0.
\end{equation}
That is,
\begin{equation}\label{eq:one.sided.temperature.jump.wall.exchange.bulk}
\vartheta - \vartheta^{\mathrm{wall}} = -\ell_q^{\scriptscriptstyle\cl{W}} \mskip2mu (\bs{q}\cdot\bs{n} -\kappa_{\mathrm{m}}\bsTs\twovdots \mskip2mu \Grads\big(\fr{1}{2}(\vel^{\mathrm{wall}}+\vel)\big) -\kappa_{\mathrm{r}} \mskip2mu \Divs(\bsTs^{\trans}\bs{\varpi}) + \Divs\bsqs - \bs{u}^{\mathrm{slip}} \cdot \br{P} (\br{S}\bs{n} + \fr{\kappa_{\mathrm{m}}}{2}\mskip2mu \Divs\bsTs)).
\end{equation}
The interface resistance \(\ell_q^{\scriptscriptstyle\cl{I}}\) multiplies a normal entropy flux, and the wall resistance \(\ell_q^{\scriptscriptstyle\cl{W}}\) multiplies a normal heat flux. At \(\alpha=-\fr{1}{2}\), expression \eqref{eq:temperature.jump.closure} specializes to \eqref{eq:one.sided.temperature.jump.general} with the pointwise identification
\begin{equation}
\ell_q^{\scriptscriptstyle\cl{I}}=\vartheta^{\mathrm{wall}}\ell_q^{\scriptscriptstyle\cl{W}}.
\end{equation}

\begin{cor}[Admissible one-sided wall conditions]\label{cor:wall.admissibility}
\leavevmode Consider the wall specialization of Theorem~\ref{thm:two.sided.admissibility} under the hypotheses of Lemma~\ref{lem:wall.dissipation}. With \(\alpha=-\fr{1}{2}\), the generalized superficial temperature is the gas-side temperature, \(\varthetas=\vartheta^-=\vartheta\). The constitutive laws \eqref{eq:surface.stress.closure.one.sided}, \eqref{eq:one.sided.coupled.slip.heatflux.closure}, and \eqref{eq:one.sided.temperature.jump.general}, with \(q_{\mathrm{eff}}^{\mathrm{wall}}\) given by \eqref{eq:qeff.wall.definition}, \(\sym L\) positive semidefinite, \(\mu_s\ge0\), \(\lambda_s+2\mu_s/d_s\ge0\), and \(\ell_q^{\scriptscriptstyle\cl{W}}\ge0\), ensure \(\cl{D}_{\scriptscriptstyle\cl{W}}\ge0\) and hence the interfacial Clausius--Duhem inequality.
\end{cor}
\begin{proof}
In view of expressions \eqref{eq:boundary.slip.velocity.def} and \eqref{eq:wall.effective.traction}, the tangential slip and heat-flux laws in \eqref{eq:one.sided.coupled.slip.heatflux.closure} are the wall specialization of \eqref{eq:two.sided.coupled.slip.heatflux.closure}. Their contribution to \eqref{eq:wall.dissipation} and the superficial stress contribution are therefore nonnegative by the quadratic forms in the proof of Theorem~\ref{thm:two.sided.admissibility}. At \(\alpha=-\fr{1}{2}\), the normal entropy flux in \eqref{eq:normal.thermal.exchange.family} is \(q_{\mathrm{eff}}^{\mathrm{wall}}/\vartheta^{\mathrm{wall}}\), so \eqref{eq:one.sided.temperature.jump.general} yields
\begin{equation}
(\vartheta^{\mathrm{wall}}-\vartheta)\dfrac{\bs{q}^{\mathrm{wall}}\cdot\bs{n}}{\vartheta^{\mathrm{wall}}} = \dfrac{\ell_q^{\scriptscriptstyle\cl{W}}}{\vartheta^{\mathrm{wall}}} \mskip2mu |q_{\mathrm{eff}}^{\mathrm{wall}}|^2 \ge0.
\end{equation}
The three contributions give \(\cl{D}_{\scriptscriptstyle\cl{W}}\ge0\), and Lemma \ref{lem:wall.dissipation} completes the proof.
\end{proof}
Equations \eqref{eq:surface.stress.closure.one.sided}, \eqref{eq:one.sided.coupled.slip.heatflux.closure}, and \eqref{eq:one.sided.temperature.jump.wall.exchange.bulk}, together with the impermeability condition
\begin{equation}
(\vel-\vel^{\mathrm{wall}})\cdot\bs{n}=0,
\end{equation}
define the one-sided nonequilibrium wall boundary conditions with superficial stress and superficial heat redistribution.

\subsection{Maxwell--Smoluchowski Boundary Conditions: Slip and Temperature-Jump Laws}

For a rigid impermeable wall, the classical Maxwell--Smoluchowski boundary conditions prescribe the tangential slip velocity and the temperature jump in terms of the tangential viscous traction, the tangential temperature gradient, and the normal heat flux. The slip condition originates from Maxwell's kinetic-theory treatment of rarefied gases \cite{Max79}, while the temperature-jump condition goes back to Smoluchowski's work on heat conduction in rarefied gases \cite{Smo98}. The Maxwell slip velocity condition with thermal creep is written as
\begin{equation}\label{eq:classical.maxwell.slip}
\bs{u}^{\mathrm{slip}} \coloneqq \br{P}(\vel-\vel^{\mathrm{wall}}) = \ell_\tau \mskip2mu \br{P}\br{S}\bs{n} + \ell_\vartheta \mskip2mu \Grads\vartheta.
\end{equation}
Here, \(\ell_\tau \ge 0\) is the tangential slip coefficient and \(\ell_\vartheta\) is the thermal-creep coefficient. In gas-kinetic form, these coefficients are commonly taken to scale as
\begin{equation}\label{eq:maxwell.coefficients.scaling}
\ell_\tau = \dfrac{2-\sigma_v}{\sigma_v}\dfrac{\lambda}{\mu} \qquad\text{and}\qquad \ell_\vartheta = \dfrac{3}{4}\frac{\mu}{\varrho\vartheta},
\end{equation}
where \(\lambda\) is the mean free path, \(\mu\) is the dynamic viscosity, and \(0<\sigma_v\le 1\) is an accommodation coefficient. The mean free path is commonly expressed in terms of the viscosity \(\mu\), specific gas constant \(R\), and pressure \(p\) as
\begin{equation}\label{eq:mean.free.path.viscosity}
\lambda = \frac{\mu}{p} \sqrt{\frac{\pi R\vartheta}{2}}.
\end{equation}

The Smoluchowski temperature-jump condition is written as
\begin{equation}\label{eq:classical.smoluchowski.temperature.jump}
\vartheta - \vartheta^{\mathrm{wall}} = - \ell_q^{\scriptscriptstyle\cl{W}} \mskip2mu \bs{q}\cdot\bs{n},
\end{equation}
where \(\ell_q^{\scriptscriptstyle\cl{W}} \ge 0\) is the temperature-jump coefficient. In gas-kinetic form, this coefficient is commonly taken to scale as
\begin{equation}\label{eq:smoluchowski.coefficient.scaling}
\ell_q^{\scriptscriptstyle\cl{W}} = \dfrac{2-\sigma_\vartheta}{\sigma_\vartheta} \dfrac{2\gamma}{\gamma+1} \dfrac{\lambda}{\mu c_p},
\end{equation}
where \(c_p>0\) is the constant specific heat at constant pressure, \(\gamma>1\) is the ratio of specific heats and \(0 < \sigma_\vartheta \le 1\) is an accommodation coefficient.

We next show how the Maxwell slip velocity law is recovered from the tangential slip law in \eqref{eq:one.sided.coupled.slip.heatflux.closure}\(_1\), and how the Smoluchowski temperature-jump law \eqref{eq:classical.smoluchowski.temperature.jump} is obtained from \eqref{eq:one.sided.temperature.jump.wall.exchange.bulk} once superficial heat redistribution and slip-power corrections are neglected. To this end, we first set
\begin{equation}\label{eq:ms.no.surface.stress}
\bsTs = \bs{0}.
\end{equation}
In this scenario, the slip velocity and the superficial heat flux are given by
\begin{equation}\label{eq:ms.closure}
\bs{u}^{\mathrm{slip}} = L_{\tau\tau} \br{P} \br{S} \bs{n} + L_{\tau\vartheta} \mskip2mu \Grads\ln\vartheta \qquad\text{and}\qquad \bsqs = -L_{\vartheta\tau} \br{P} \br{S} \bs{n} - L_{\vartheta\vartheta} \mskip2mu \Grads\ln\vartheta,
\end{equation}
where the expression \eqref{eq:ms.closure}\(_1\) with
\begin{equation}\label{eq:ms.slip.coefficients}
\ell_{\tau} = L_{\tau\tau} \qquad\text{and}\qquad \vartheta\ell_{\vartheta} = L_{\tau\vartheta},
\end{equation}
is recognized as the Maxwell slip velocity law with thermal creep.

With vanishing superficial stress, the temperature-jump law \eqref{eq:one.sided.temperature.jump.wall.exchange.bulk} takes the form
\begin{equation}\label{eq:ms.temperature.jump.wall.exchange.bulk}
\vartheta - \vartheta^{\mathrm{wall}} = -\ell_q^{\scriptscriptstyle\cl{W}} \mskip2mu (\bs{q}\cdot\bs{n} + \Divs\bsqs - \bs{u}^{\mathrm{slip}} \cdot \br{P} \br{S} \bs{n}).
\end{equation}
For vanishing superficial stress, the superficial heat-redistribution and slip-power terms in \eqref{eq:ms.temperature.jump.wall.exchange.bulk} also appear in the thermal boundary condition of Fried \& Gurtin \cite[(9.5)]{Fri07}.\footnote{On a rigid impermeable wall patch with uniform gas temperature along the patch, compare the diagonal mobility of Fried \& Gurtin \cite[(8.8)]{Fri07} with a symmetric positive-semidefinite mobility having the same diagonal coefficients and \(L_{\vartheta\tau}=L_{\tau\vartheta}\ne0\). For a common tangential traction field, \eqref{eq:ms.closure} gives identical slip and slip power, with superficial heat fluxes \(\bs{0}\) and \(-L_{\vartheta\tau}\br{P}\br{S}\bs{n}\), respectively. A prescribed temperature jump and a common positive thermal resistance fix the effective normal heat flux. By \eqref{eq:ms.temperature.jump.wall.exchange.bulk}, the difference in the required normal gas heat flux (coupled minus diagonal) is \(\mskip2mu \Divs(L_{\vartheta\tau}\br{P}\br{S}\bs{n})\).}

The classical Maxwell--Smoluchowski pair is obtained from \eqref{eq:ms.closure} and \eqref{eq:ms.temperature.jump.wall.exchange.bulk} as an algebraic reduction and does not, in general, satisfy the separately nonnegative conditions of the sufficient constitutive construction \eqref{eq:one.sided.coupled.surface.law}. First, imposing \(\bsqs=\bs{0}\) as a constitutive law while retaining thermal creep, \(L_{\tau\vartheta}\ne0\), suppresses the superficial heat-flux response required by positive semidefiniteness of the symmetric part of the coupled tangential mobility. Second, the interfacial balance of energy identifies the heat flux conjugate to the temperature jump as \(q_{\mathrm{eff}}^{\mathrm{wall}}=\bs{q}\cdot\bs{n}+\mskip2mu \Divs\bsqs-\bs{u}^{\mathrm{slip}}\cdot\br{P}\br{S}\bs{n}\). Replacing \(q_{\mathrm{eff}}^{\mathrm{wall}}\) by \(\bs{q}\cdot\bs{n}\), as in the classical Smoluchowski condition, neglects superficial heat redistribution and the slip-power correction in the temperature-jump law, so nonnegativity of the normal interfacial dissipation is no longer guaranteed. Failure of this separate nonnegativity condition does not imply failure of the total inequality \eqref{eq:wall.dissipation}, as we show in what follows.

\begin{prop}[Classical wall laws without thermal creep]\label{prop:classical.no.creep}
Consider a rigid impermeable wall with positive gas and wall temperatures, satisfying the interfacial momentum and energy balances, with no superficial stress or superficial heat flux, and no thermal creep:
\begin{equation}\label{eq:ms.classical.no.creep.assumptions}
\bsTs=\bs{0} \qquad\text{and}\qquad \bsqs=\bs{0}, \qquad\text{with}\qquad \ell_\vartheta=0,\qquad \vartheta>0,\qquad \vartheta^{\mathrm{wall}}>0.
\end{equation}
Retain the classical constitutive pair
\begin{equation}\label{eq:ms.classical.no.creep.pair}
\bs{u}^{\mathrm{slip}}=\ell_\tau\br{P}\br{S}\bs{n} \qquad\text{and}\qquad\vartheta-\vartheta^{\mathrm{wall}}=-\ell_q^{\scriptscriptstyle\cl{W}}\bs{q}\cdot\bs{n}, \qquad\text{with}\qquad \ell_\tau\ge0,\qquad \ell_q^{\scriptscriptstyle\cl{W}}>0.
\end{equation}
Then, the total wall dissipation is nonnegative:
\begin{equation}\label{eq:ms.classical.no.creep.total.dissipation}
\cl{D}_{\scriptscriptstyle\cl{W}}=\frac{\vartheta}{\vartheta^{\mathrm{wall}}}\ell_\tau|\br{P}\br{S}\bs{n}|^2+\frac{(\vartheta^{\mathrm{wall}}-\vartheta)^2}{\vartheta^{\mathrm{wall}}\ell_q^{\scriptscriptstyle\cl{W}}}\ge0.
\end{equation}
The conclusion also holds for \(\ell_q^{\scriptscriptstyle\cl{W}}=0\), interpreted through the classical temperature-jump law.
\end{prop}
\begin{proof}
The interfacial energy balance \eqref{eq:wall.heatflux} must still hold, giving
\begin{equation}\label{eq:ms.classical.no.creep.energy}
\bs{q}^{\mathrm{wall}}\cdot\bs{n}
=\bs{q}\cdot\bs{n}-\bs{u}^{\mathrm{slip}}\cdot\br{P}\br{S}\bs{n}.
\end{equation}
Substituting this balance into \eqref{eq:wall.dissipation} yields
\begin{equation}
\begin{aligned}
\cl{D}_{\scriptscriptstyle\cl{W}}
&=\bs{u}^{\mathrm{slip}}\cdot\br{P}\br{S}\bs{n}+\frac{\vartheta^{\mathrm{wall}}-\vartheta}{\vartheta^{\mathrm{wall}}}\bs{q}^{\mathrm{wall}}\cdot\bs{n}\\[4pt]
&=\frac{\vartheta}{\vartheta^{\mathrm{wall}}}\bs{u}^{\mathrm{slip}}\cdot\br{P}\br{S}\bs{n}+\frac{\vartheta^{\mathrm{wall}}-\vartheta}{\vartheta^{\mathrm{wall}}}\bs{q}\cdot\bs{n}\\[4pt]
&=\frac{\vartheta}{\vartheta^{\mathrm{wall}}}\ell_\tau|\br{P}\br{S}\bs{n}|^2+\frac{(\vartheta^{\mathrm{wall}}-\vartheta)^2}{\vartheta^{\mathrm{wall}}\ell_q^{\scriptscriptstyle\cl{W}}}\ge0.
\end{aligned}
\end{equation}
Nevertheless, the separate normal contribution is
\begin{equation}\label{eq:ms.classical.no.creep.normal.dissipation}
\frac{\vartheta^{\mathrm{wall}}-\vartheta}{\vartheta^{\mathrm{wall}}}
 \bs{q}^{\mathrm{wall}}\cdot\bs{n}
=\frac{(\vartheta^{\mathrm{wall}}-\vartheta)^2}
       {\vartheta^{\mathrm{wall}}\ell_q^{\scriptscriptstyle\cl{W}}}
 -\frac{\vartheta^{\mathrm{wall}}-\vartheta}{\vartheta^{\mathrm{wall}}}
  \ell_\tau|\br{P}\br{S}\bs{n}|^2.
\end{equation}
It is negative when \(\vartheta^{\mathrm{wall}}>\vartheta\) and
\(\ell_\tau|\br{P}\br{S}\bs{n}|^2>
(\vartheta^{\mathrm{wall}}-\vartheta)/\ell_q^{\scriptscriptstyle\cl{W}}\),
without violating the total inequality. The temperature continuity case
\(\ell_q^{\scriptscriptstyle\cl{W}}=0\) is treated from the classical jump law: \(\vartheta=\vartheta^{\mathrm{wall}}\) and
\(\cl{D}_{\scriptscriptstyle\cl{W}}=\ell_\tau|\br{P}\br{S}\bs{n}|^2\ge0\). The separate nonnegativity imposed through \eqref{eq:one.sided.coupled.surface.law} is sufficient for admissibility. As \eqref{eq:ms.classical.no.creep.normal.dissipation} shows, the normal contribution can be negative while the total wall dissipation in \eqref{eq:wall.dissipation} remains nonnegative.
\end{proof}

\begin{rmk}[Classical wall laws with thermal creep]\label{rmk:classical.thermal.creep}
With thermal creep retained, let \(\ell_\tau>0\), \(\ell_\vartheta\ne0\), and take the superficial stress and superficial heat flux to vanish. At a point where \(\vartheta=\vartheta^{\mathrm{wall}}>0\), \(\bs{q}\cdot\bs{n}=0\), and \(\Grads\vartheta\ne\bs{0}\), the classical temperature-jump law \eqref{eq:classical.smoluchowski.temperature.jump} holds. The interfacial energy balance \eqref{eq:wall.heatflux} gives \(\bs{q}^{\mathrm{wall}}\cdot\bs{n}=-\bs{u}^{\mathrm{slip}}\cdot\br{P}\br{S}\bs{n}\). Choosing
\begin{equation}
\br{P}\br{S}\bs{n}=-\dfrac{\ell_\vartheta}{2\ell_\tau} \mskip2mu \Grads\vartheta,
\end{equation}
the Maxwell slip law \eqref{eq:classical.maxwell.slip} and the wall dissipation expression \eqref{eq:wall.dissipation} yield
\begin{equation}
\cl{D}_{\scriptscriptstyle\cl{W}}=\bs{u}^{\mathrm{slip}}\cdot\br{P}\br{S}\bs{n}=-\dfrac{\ell_\vartheta^2}{4\ell_\tau}|\mskip2mu \Grads\vartheta|^2<0.
\end{equation}
Thus, with vanishing superficial stress and superficial heat flux, the classical Maxwell--Smoluchowski pair with thermal creep admits interfacial states with negative pointwise dissipation in this interfacial continuum theory.
\end{rmk}

The coefficient \(L_{\vartheta\vartheta}\) is not fixed by the classical Maxwell--Smoluchowski theory, since the latter prescribes only the tangential slip coefficient, the thermal-creep coefficient, and the normal temperature-jump coefficient. The thermal contribution to \(\bsqs\) is \(-L_{\vartheta\vartheta}\mskip2mu \Grads\ln\vartheta=-(L_{\vartheta\vartheta}/\vartheta)\mskip2mu \Grads\vartheta\), so the superficial heat conductivity associated with the temperature gradient is \(L_{\vartheta\vartheta}/\vartheta\). Waldmann \cite[(10.14)]{Wal67} required a positive determinant for the symmetric matrix coupling slip and superficial heat flux, while in the present formulation nonnegative tangential dissipation requires only that \(\sym L\) be positive semidefinite. Microscopic reversibility motivates Onsager symmetry in linear response near equilibrium. In deriving the Maxwell conductivity bound, we assume this symmetry for finite tangential slip and temperature jumps.
\begin{cor}[Lower bound on superficial heat conductivity]\label{cor:superficial.conductivity}
In the constitutive construction of Corollary~\ref{cor:wall.admissibility}, use the identifications \eqref{eq:ms.slip.coefficients} with the Maxwell coefficients \eqref{eq:maxwell.coefficients.scaling}, and impose Onsager symmetry, \(L_{\vartheta\tau}=L_{\tau\vartheta}\). Suppose that \(\mu>0\), \(\varrho>0\), \(\lambda>0\), and \(0<\sigma_v\le1\). Then, the tangential mobility is positive semidefinite if and only if
\begin{equation}\label{eq:Lvv.mobility.lower.bound}
L_{\vartheta\vartheta}\ge \frac{L_{\tau\vartheta}^2}{L_{\tau\tau}}.
\end{equation}
With the Maxwell coefficients, the lower bound is
\begin{equation}\label{eq:Lvv.minimum.maxwell.final}
L_{\vartheta\vartheta}^{\mathrm{min}} = \dfrac{9}{16} \dfrac{\sigma_v}{2-\sigma_v} \frac{\mu^3}{\varrho^2\lambda}.
\end{equation}
Equality gives a singular positive-semidefinite tangential mobility, while strict inequality gives a positive-definite tangential mobility.
\end{cor}
\begin{proof}
Under Onsager symmetry and \(L_{\tau\tau}>0\), the determinant condition in \eqref{eq:one.sided.coupled.surface.law} is \(L_{\tau\tau}L_{\vartheta\vartheta}-L_{\tau\vartheta}^2\ge0\), which is equivalent to \eqref{eq:Lvv.mobility.lower.bound}. Using the Maxwell identifications
\begin{equation}\label{eq:Ltautau.Ltautheta.maxwell.identification}
L_{\tau\tau} = \ell_\tau = \dfrac{2-\sigma_v}{\sigma_v}\dfrac{\lambda}{\mu} \qquad\text{and}\qquad L_{\tau\vartheta}=\vartheta\ell_\vartheta = \dfrac{3}{4}\dfrac{\mu}{\varrho},
\end{equation}
we obtain \eqref{eq:Lvv.minimum.maxwell.final}. The assertions concerning singularity and positive definiteness follow from the determinant and \(L_{\tau\tau}>0\).
\end{proof}

\subsection{Dimensionless Maxwell--Smoluchowski and generalized wall conditions}\label{sc:dimensionless.wall.conditions}

We adopt the nondimensionalization based on the reference quantities \((\rho_{\infty}^{\star},U_{\infty}^{\star},L^{\star},T_{\infty}^{\star})\) for density, velocity, length, and temperature. Symbols carrying a superscript \(\star\) denote dimensional fields, which are related to their dimensionless counterparts by
\begin{equation}\label{eq:nd.variables.wall}
\begin{gathered}
\varrho = \dfrac{\varrho^{\star}}{\rho_\infty^\star}, \qquad \vel = \dfrac{\vel^{\star}}{U_\infty^\star}, \qquad \vartheta = \dfrac{\vartheta^{\star}}{T_\infty^\star}, \qquad p = \dfrac{p^{\star}}{\rho_\infty^\star U_{\infty}^{\star 2}}, \qquad \varepsilon = \dfrac{\varepsilon^{\star}}{U_{\infty}^{\star 2}}, \qquad e = \dfrac{e^{\star}}{U_{\infty}^{\star 2}}, \qquad t = \dfrac{t^{\star} U_\infty^\star}{L^{\star}}, \\[4pt]
\mskip2mu \Grad = L^{\star} \mskip2mu \Grad^{\!\star}, \qquad \mskip2mu \Div = L^{\star} \mskip2mu \Div^{\!\star}, \qquad \mskip2mu \Grads = L^{\star} \mskip2mu \Grads^{\!\star}, \qquad\text{and}\qquad \mskip2mu \Divs = L^{\star} \mskip2mu \Divs^{\!\star}.
\end{gathered}
\end{equation}
The shear viscosity and thermal conductivity respectively scale according to
\begin{equation}\label{eq:nd.material.coefficients.wall}
\mu = \dfrac{\mu^{\star}}{\mu_\infty^\star} \qquad\text{and}\qquad \kappa = \dfrac{\kappa^{\star}}{\kappa_\infty^\star}.
\end{equation}
Stokes' hypothesis is assumed for the bulk viscous stress. The bulk stress, heat flux, superficial stress, and superficial heat flux are respectively made dimensionless by
\begin{equation}\label{eq:nd.wall.flux.scalings}
\br{S} = \dfrac{L^{\star}}{\mu_\infty^\star U_\infty^\star}\br{S}^{\star}, \qquad \bs{q} = \dfrac{L^{\star}}{\kappa_\infty^\star T_\infty^\star}\bs{q}^{\star}, \qquad \bsTs = \dfrac{1}{\mu_\infty^\star U_\infty^\star}\bsTs^{\star}, \qquad\text{and}\qquad \bsqs = \dfrac{1}{\kappa_\infty^\star T_\infty^\star}\bsqs^{\star}.
\end{equation}
The superficial viscosities and superficial heat-conductivity coefficient scale according to
\begin{equation}\label{eq:nd.superficial.coefficients.wall}
\mu_s = \dfrac{\mu_s^{\star}}{\mu_\infty^\star L^{\star}}, \qquad \lambda_s = \dfrac{\lambda_s^{\star}}{\mu_\infty^\star L^{\star}}, \qquad\text{and}\qquad L_{\vartheta\vartheta} = \dfrac{L_{\vartheta\vartheta}^{\star}}{\kappa_\infty^\star T_\infty^\star L^{\star}}.
\end{equation}
The corresponding nondimensional numbers are
\begin{equation}\label{eq:dimensionless.numbers.wall}
\mathrm{Ma} = \dfrac{U_\infty^\star}{c_\infty^\star}, \qquad \mathrm{Re} = \dfrac{\rho_\infty^\star U_{\infty}^{\star} L^{\star}}{\mu_\infty^\star}, \qquad \mathrm{Pr} = \dfrac{c_p \mu_\infty^\star}{\kappa_\infty^\star}, \qquad\text{where}\qquad c_{\infty}^{\star} = \sqrt{\gamma R T_\infty^\star}.
\end{equation}
For a calorically perfect ideal gas with specific gas constant \(R\), constant specific heats \(c_p\) and \(c_v\), and \(\gamma=c_p/c_v>1\), the dimensionless specific internal energy, specific total energy, and pressure are, respectively, given by
\begin{equation}\label{eq:nd.energy.wall}
\varepsilon = \dfrac{\vartheta}{\gamma(\gamma - 1)\mathrm{Ma}^2}, \qquad e = \varepsilon + \dfrac{1}{2}|\vel|^2, \qquad\text{and}\qquad p = \dfrac{1}{\gamma\mathrm{Ma}^2}\varrho\vartheta.
\end{equation}
Equivalently, the pressure can be expressed in terms of the specific total energy as
\begin{equation}\label{eq:nd.pressure.wall.alternative}
p = \varrho(\gamma-1)(e-\fr{1}{2}|\vel|^2).
\end{equation}
The dimensionless local mean free path associated with \eqref{eq:mean.free.path.viscosity} is
\begin{equation}\label{eq:num.local.mean.free.path}
\lambda \coloneqq \dfrac{\mathrm{Ma}}{\mathrm{Re}}\sqrt{\dfrac{\pi\gamma}{2\vartheta}}\dfrac{\mu(\vartheta)}{\varrho}.
\end{equation}

With these scalings, the dimensionless Maxwell slip velocity condition with thermal creep is
\begin{equation}\label{eq:nd.maxwell.slip}
\bs{u}^{\mathrm{slip}} = \dfrac{2-\sigma_v}{\sigma_v}\dfrac{\mathrm{Ma}}{\mathrm{Re}}\sqrt{\dfrac{\pi\gamma}{2\vartheta}}\dfrac{\mu(\vartheta)}{\varrho}\br{P}((\Grad\vel+(\Grad\vel)^{\trans})\bs{n})+\dfrac{3}{4}\dfrac{1}{\mathrm{Re}}\dfrac{\mu(\vartheta)}{\varrho\vartheta}\mskip2mu \Grads\vartheta.
\end{equation}
The impermeability condition is
\begin{equation}\label{eq:nd.velocity.impermeability.wall}
(\vel - \vel^{\mathrm{wall}}) \cdot \bs{n} = 0.
\end{equation}
For the classical Maxwell--Smoluchowski reduction, we define the Maxwell effective tangential traction by
\begin{equation}\label{eq:nd.ms.effective.traction}
\bs{\tau}_{\mathrm{MS}}^{\mathrm{eff}} \coloneqq \br{P}\br{S}\bs{n}.
\end{equation}
Since \(\bs{\tau}_{\mathrm{MS}}^{\mathrm{eff}}=2\mu(\vartheta)\br{P}\br{D}\bs{n}\), with \(\br{D}=\fr{1}{2}(\Grad\vel+(\Grad\vel)^{\trans})\), the Maxwell slip velocity law may be written as
\begin{equation}\label{eq:nd.maxwell.slip.mobility.form}
\bs{u}^{\mathrm{slip}} = L_{\tau\tau}^{\mathrm{MS}} \mskip2mu \bs{\tau}_{\mathrm{MS}}^{\mathrm{eff}} + L_{\tau\vartheta}^{\mathrm{MS}} \mskip2mu \Grads\ln\vartheta,
\end{equation}
where
\begin{equation}\label{eq:nd.maxwell.mobility.coefficients}
L_{\tau\tau}^{\mathrm{MS}} = \dfrac{2-\sigma_v}{\sigma_v}\dfrac{\mathrm{Ma}}{\mathrm{Re}}\sqrt{\dfrac{\pi\gamma}{2\vartheta}}\dfrac{1}{\varrho} \qquad\text{and}\qquad L_{\tau\vartheta}^{\mathrm{MS}} = \dfrac{3}{4}\dfrac{1}{\mathrm{Re}}\dfrac{\mu(\vartheta)}{\varrho}.
\end{equation}
The classical dimensionless Smoluchowski temperature-jump condition is
\begin{equation}\label{eq:nd.smoluchowski.temperature.jump}
\vartheta - \vartheta^{\mathrm{wall}} = \dfrac{2-\sigma_\vartheta}{\sigma_\vartheta}\dfrac{2\gamma}{\gamma+1}\dfrac{\mathrm{Ma}}{\varrho \mskip2mu \mathrm{Re}}\sqrt{\dfrac{\pi\gamma}{2\vartheta}}\dfrac{\kappa(\vartheta)}{\mathrm{Pr}}\big(\Grad\vartheta\cdot\bs{n}\big).
\end{equation}
Additionally, we introduce the dimensionless temperature-jump coefficient
\begin{equation}\label{eq:nd.thermal.jump.length}
\ell_q^{\mathrm{MS}} \coloneqq \dfrac{2-\sigma_\vartheta}{\sigma_\vartheta}\dfrac{2\gamma}{\gamma+1}\dfrac{\mathrm{Ma}}{\varrho \mskip2mu \mathrm{Re}}\sqrt{\dfrac{\pi\gamma}{2\vartheta}}\dfrac{1}{\mathrm{Pr}}.
\end{equation}
The conversion factor between mechanical slip power and heat flux under the scalings \eqref{eq:nd.wall.flux.scalings} is
\begin{equation}\label{eq:nd.slip.power.conversion.factor}
\beta_{\mathrm{mech}} \coloneqq \dfrac{\mu_\infty^\star U_{\infty}^{\star 2}}{\kappa_\infty^\star T_\infty^\star} = (\gamma-1)\mathrm{Pr}\mathrm{Ma}^2.
\end{equation}
When superficial stress is retained, we define the generalized effective tangential traction and the generalized slip-power traction by
\begin{equation}\label{eq:nd.generalized.wall.tractions}
\bs{\tau}_{\mathrm{gen}}^{\mathrm{eff}} \coloneqq \br{P}\big(\br{S}\bs{n}+(\fr{\kappa_{\mathrm{m}}}{2}-\kappa_{\mathrm{r}}) \mskip2mu  \Divs\bsTs\big) \qquad\text{and}\qquad \bs{\tau}_{\mathrm{gen}}^{\mathrm{pow}} \coloneqq \br{P}\big(\br{S}\bs{n}+\fr{\kappa_{\mathrm{m}}}{2} \mskip2mu \Divs\bsTs\big).
\end{equation}
With the Maxwell coefficients and dimensional Onsager symmetry, the dimensionless generalized slip and superficial heat-flux laws are
\begin{equation}\label{eq:nd.generalized.slip.surface.heatflux}
\bs{u}^{\mathrm{slip}} = L_{\tau\tau}^{\mathrm{MS}}\bs{\tau}_{\mathrm{gen}}^{\mathrm{eff}} + L_{\tau\vartheta}^{\mathrm{MS}}\mskip2mu \Grads\ln\vartheta \qquad\text{and}\qquad \bsqs = -\beta_{\mathrm{mech}}L_{\tau\vartheta}^{\mathrm{MS}}\bs{\tau}_{\mathrm{gen}}^{\mathrm{eff}} - L_{\vartheta\vartheta}\mskip2mu \Grads\ln\vartheta.
\end{equation}
Because \(\bsqs\) is scaled with the thermal superficial heat-flux scale, whereas \(\bs{\tau}_{\mathrm{gen}}^{\mathrm{eff}}\) is scaled with the mechanical traction scale, the cross-coefficient in the superficial heat-flux law appears with the conversion factor \(\beta_{\mathrm{mech}}\). The dimensionless effective normal heat flux is
\begin{equation}\label{eq:nd.qeff.wall.general}
q_{\mathrm{eff}}^{\mathrm{wall}} \coloneqq \bs{q}\cdot\bs{n} + \Divs\bsqs -\beta_{\mathrm{mech}}\kappa_{\mathrm{m}}\bsTs\twovdots \mskip2mu \Grads\big(\fr{1}{2}(\vel^{\mathrm{wall}}+\vel)\big) - \beta_{\mathrm{mech}}\kappa_{\mathrm{r}} \mskip2mu \Divs(\bsTs^{\trans}\bs{\varpi}) - \beta_{\mathrm{mech}}\bs{u}^{\mathrm{slip}}\cdot\bs{\tau}_{\mathrm{gen}}^{\mathrm{pow}}.
\end{equation}
Using \(\bs{q}\cdot\bs{n}=-\kappa(\vartheta)\mskip2mu \Grad\vartheta\cdot\bs{n}\), the dimensionless generalized temperature-jump condition becomes
\begin{multline}\label{eq:nd.generalized.temperature.jump}
\vartheta - \vartheta^{\mathrm{wall}} = \ell_q^{\mathrm{MS}} \big(\kappa(\vartheta)\mskip2mu \Grad\vartheta\cdot\bs{n} - \Divs\bsqs \\[4pt]
+\beta_{\mathrm{mech}}\kappa_{\mathrm{m}}\bsTs\twovdots \mskip2mu \Grads\big(\fr{1}{2}(\vel^{\mathrm{wall}}+\vel)\big)+\beta_{\mathrm{mech}}\kappa_{\mathrm{r}} \mskip2mu \Divs(\bsTs^{\trans}\bs{\varpi}) + \beta_{\mathrm{mech}}\bs{u}^{\mathrm{slip}}\cdot\bs{\tau}_{\mathrm{gen}}^{\mathrm{pow}}\big).
\end{multline}
The superficial stress is given by the dimensionless counterpart of \eqref{eq:surface.stress.closure}, namely
\begin{equation}\label{eq:nd.surface.stress.closure.wall}
\bsTs = 2\mu_s\br{D}_{\mskip-3mu\scriptscriptstyle\srf}+\lambda_s(\tr\br{D}_{\mskip-3mu\scriptscriptstyle\srf})\br{P}, \qquad\text{where } \mu_s \ge 0, \qquad \lambda_s+\dfrac{2\mu_s}{d_s}\ge0.
\end{equation}
Here, the stretching tensor is given by
\begin{equation}\label{eq:nd.surface.slip.strain.rate}
\br{D}_{\mskip-3mu\scriptscriptstyle\srf} = \fr{1}{2}\br{P} (\Grads\vels+(\Grads\vels)^{\trans})\br{P} \qquad\text{and}\qquad \vels=\kappa_{\mathrm{m}}\vel^{\mathrm{wall}}+(\kappa_{\mathrm{r}}-\fr{\kappa_{\mathrm{m}}}{2})\bs{\varpi} \qquad\text{with } \bs{\varpi}=-\bs{u}^{\mathrm{slip}}.
\end{equation}
For rigid wall motion, the specilization in \eqref{eq:rigid.wall.surface.stress.reduction} applies. In the absence of an independent kinetic calibration for superficial heat conductivity \(L_{\vartheta\vartheta}\), we use the multiplicative parameterization,
\begin{equation}\label{eq:nd.Lvv.alpha.definition}
L_{\vartheta\vartheta}\coloneqq \alpha_\vartheta L_{\vartheta\vartheta}^{\mathrm{min}}, \qquad \alpha_\vartheta > 1.
\end{equation}
With the mechanical slip power multiplied by \(\beta_{\mathrm{mech}}\), the quadratic form governing the coupled tangential dissipation is degenerate positive semidefinite at \(\alpha_\vartheta=1\) and positive definite for \(\alpha_\vartheta>1\). Values \(\alpha_\vartheta<1\) violate this nonnegativity condition and are excluded. In dimensional variables, the corresponding lower bound is
\begin{equation}\label{eq:dim.Lvv.minimum.maxwell}
(L_{\vartheta\vartheta}^{\star})_{\mathrm{min}}=\dfrac{9}{16}\dfrac{\sigma_v}{2-\sigma_v}\dfrac{(\mu^\star)^3}{(\varrho^\star)^2\lambda^\star}.
\end{equation}
Equivalently, in the dimensionless mobility form \eqref{eq:nd.generalized.slip.surface.heatflux}, the lower bound is
\begin{equation}\label{eq:nd.Lvv.minimum.maxwell}
L_{\vartheta\vartheta}^{\mathrm{min}} = \beta_{\mathrm{mech}}\dfrac{(L_{\tau\vartheta}^{\mathrm{MS}})^2}{L_{\tau\tau}^{\mathrm{MS}}}.
\end{equation}
Equations \eqref{eq:nd.velocity.impermeability.wall}, \eqref{eq:nd.generalized.slip.surface.heatflux}, \eqref{eq:nd.generalized.temperature.jump}, and \eqref{eq:nd.surface.stress.closure.wall} define the dimensionless generalized nonequilibrium wall conditions with both superficial stress and superficial heat redistribution.

Finally, the wall laws recover no slip and temperature continuity in a regular small-mean-free-path limit with \(\kappa_{\mathrm{m}}\) and \(\kappa_{\mathrm{r}}\) fixed. In the dimensionless setting above, let the Knudsen number be \(\mathrm{Kn}_{\infty}\coloneqq\sqrt{\pi\gamma/2}\,\mathrm{Ma}/\mathrm{Re}\to0\), with \(\mathrm{Ma}>0\), \(\mathrm{Pr}>0\), \(\gamma>1\), and the accommodation coefficients \(0<\sigma_v,\sigma_\vartheta\le1\) fixed. Suppose that the gas density and temperature remain bounded away from zero, that \(\mu(\vartheta)\) remains bounded, and that the effective traction \(\bs{\tau}_{\mathrm{gen}}^{\mathrm{eff}}\), the tangential temperature gradient \(\Grads\ln\vartheta\), and the effective normal heat flux \(q_{\mathrm{eff}}^{\mathrm{wall}}\) remain uniformly bounded. The coefficients in \eqref{eq:nd.maxwell.mobility.coefficients} and \eqref{eq:nd.thermal.jump.length} are then \(O(\mathrm{Kn}_{\infty})\). Hence, the slip law \eqref{eq:nd.generalized.slip.surface.heatflux} and the temperature-jump law \eqref{eq:nd.generalized.temperature.jump}, with \eqref{eq:nd.qeff.wall.general}, give
\begin{equation}\label{eq:wall.no.slip.consistency}
\bs{u}^{\mathrm{slip}}=O(\mathrm{Kn}_{\infty}) \qquad\text{and}\qquad \vartheta-\vartheta^{\mathrm{wall}}=O(\mathrm{Kn}_{\infty}).
\end{equation}
Together with impermeability \eqref{eq:nd.velocity.impermeability.wall}, this yields \(\vel-\vel^{\mathrm{wall}}\to\bs{0}\) and \(\vartheta-\vartheta^{\mathrm{wall}}\to0\).

\section*{Declarations}

\medskip\noindent\textbf{Funding} This work was supported by the EPSRC Impact Acceleration Account (IAA).

\medskip\noindent\textbf{Data availability} No datasets were generated or analysed during the current study.

\medskip\noindent\textbf{Ethical approval} Not applicable.

\medskip\noindent\textbf{Competing interests} The author declares no competing interests.